\documentclass[11pt,a4paper]{article}
\usepackage{jheppub}
\usepackage[T1]{fontenc}
\usepackage{mathtools}
\usepackage{booktabs,array}
\usepackage{braket}
\usepackage{microtype}
\usepackage{cleveref}
\usepackage{orcidlink}

\newcommand{\dd}{\mathrm d}

\title{Near-horizon linearized gravity and soft graviton theorem in $D>3$}

\author{\orcidlink{0000-0003-1858-0405}Kai-Yu Zhang}
\affiliation{Institute for Theoretical Physics, TU Wien, Wiedner Hauptstrasse 8--10/136, A-1040 Vienna, Austria}
\emailAdd{kaiyu.zhang@student.tuwien.ac.at}
\abstract{We study linearized gravity near the black hole and cosmological horizons of Schwarzschild--de Sitter spacetime in generic dimensions $D>3$. We derive the near-horizon solution space in Newman--Unti gauge and construct the phase space and supertranslation charges under suitable fall-off conditions. Using the gauge-invariant master equations, we reconstruct the radiative data in the same gauge and show that, unlike at null infinity, the fall-off conditions admitting gravitational news near horizons are independent of the spacetime dimension. We derive the leading soft graviton theorem from the supertranslation Ward identity. When expressed in the same normalized spherical-mode basis, the near-horizon and flat-space soft factors agree up to an overall factor in $D=4$ but differ in their frequency and angular dependence for $D>4$.}

\begin{document}

\maketitle

\section{Introduction}

The infrared structure of gravity has received renewed attention due to the connection between soft theorems, asymptotic symmetries and gravitational memory effects \cite{Weinberg:1965nx,Strominger:2013jfa,He:2014laa,Strominger:2014pwa,Strominger:2017zoo}. In four-dimensional asymptotically flat spacetimes, Weinberg's leading soft graviton theorem is equivalent to the Ward identity associated with BMS supertranslations \cite{Bondi:1962px,Sachs:1962wk,He:2014laa}. The relation between soft graviton theorems and  asymptotic symmetry has also been explored at subleading and sub-subleading orders \cite{Kapec:2014opa,Campiglia:2014yka,Campiglia:2015yka,Pasterski:2015tva,Campiglia:2016jdj,Campiglia:2016efb,Conde:2016rom,Freidel:2021dfs}. Scattering amplitudes can be expressed as conformal correlators on the celestial sphere \cite{Pasterski:2016qvg,Pasterski:2017kqt}. In this formulation, soft theorems are related to Ward identities of celestial correlators \cite{Kapec:2016jld,Donnay:2018neh,Puhm:2019zbl,Raclariu:2021zjz,Donnay:2023mrd}. The soft hair proposal of Hawking, Perry and Strominger \cite{Hawking:2016msc,Hawking:2016sgy} has stimulated considerable interest in the infrared structure of black holes. Related developments include near-horizon symmetries and charges \cite{Donnay:2015abr,Donnay:2016ejv,Shi:2016jtn,Grumiller:2019fmp,Adami:2020amw,Liu:2022uox}, gravitational and electromagnetic soft hair \cite{Averin:2016ybl,Mao:2016pwq,Choi:2018oel,Choi:2019fuq,Haco:2018ske}, and horizon memory effects \cite{Hotta:2016qtv,Donnay:2018ckb,Rahman:2019bmk}. The phase space and charge structure of gravity have also been studied at more general null boundaries \cite{Chandrasekaran:2018aop,Hopfmuller:2018fni,Adami:2021nnf,Chandrasekaran:2023vzb}. Near-horizon soft theorems have been derived from Ward identities in both gauge theory and gravity \cite{Cheng:2022xyr,Cheng:2022xgm,Mao:2023rca,Mao:2023dsy,Mao:2024phf,Zhuge:2026oap}. More recently, the infrared triangle has been studied for scalar QED near a Schwarzschild horizon \cite{Feleppa:2026inb}.

Soft theorems have also been studied in higher-dimensional gauge theory and gravity \cite{Kapec:2014zla,He:2019jjk,He:2019pll,He:2023bvv,Schwab:2014xua,Zlotnikov:2014sva,Kalousios:2014uva,Laddha:2017ygw,Kapec:2015vwa,Aggarwal:2018ilg,Colferai:2020rte}. The asymptotic symmetries, conserved charges and phase space of linearized gravity have been studied at null and spatial infinity \cite{Conde:2016rom,Kapec:2015vwa,Campoleoni:2017qot,Aggarwal:2018ilg,Fuentealba:2020ghw,Colferai:2020rte,Sudhakar:2023uan}. At null infinity, the leading radiative fall-offs of electromagnetic and gravitational fields depend on the spacetime dimension, occurring at integer powers of $1/r$ in even dimensions and half-integer powers in odd dimensions for $D>3$ \cite{Hollands:2003ie,Hollands:2004ac,Tanabe:2011es,Campoleoni:2017qot,He:2019jjk,Satishchandran:2019pyc}. The gravitational memory effect also depends on whether the spacetime dimension is even or odd \cite{Pate:2017fgt,Satishchandran:2017pek,Satishchandran:2019pyc}. Three dimensions are special since there are no propagating gravitons, but an analogue of the soft graviton theorem has been established for gravity~\cite{Cotler:2024cia}. In our recent work on the near-horizon soft photon theorem \cite{Zhang:2026nea}, we showed that the same regular fall-off conditions admit Maxwell news near nonextremal spherical horizons in any dimension $D>3$. It is then natural to ask whether a similar result holds for gravity.

In this work, we study linearized gravity near both the black hole and cosmological horizons of nonextremal Schwarzschild--de Sitter (SdS) spacetime in $D>3$. Our analysis thus covers both Schwarzschild--Tangherlini and de Sitter spacetimes in the corresponding limits. Working in Newman--Unti (NU) gauge, we solve the Pauli--Fierz equations coupled to a conserved stress tensor and obtain the general near-horizon solution space with regular fall-off conditions. The leading tracefree angular component of the metric perturbation is free data, admitting nonvanishing gravitational news in any dimension $D>3$. We derive the near-horizon surface charges and determine further fall-off conditions under which the supertranslation charge admits a decomposition into soft and hard parts.  We also construct the extended horizon phase space and show that the soft charge generates supertranslations.

Using the gauge-invariant formulation of gravitational perturbations \cite{Kodama:2003jz}, we reconstruct the metric perturbations in NU gauge and compare their radiative fall-offs near horizons with those at null infinity in the asymptotically flat case. For master fields admitting regular expansions, the reconstructed metric fields contain dimension-dependent radial factors that lead to half-integer powers of $1/r$ at null infinity in odd dimensions. Thus, imposing an integer-power expansion at null infinity excludes the leading radiative data in odd dimensions. Near horizons at finite radius, these factors admit regular expansions in integer powers of $\rho=r-r_{\rm H}$ for any $D>3$.

Since the SdS background does not possess spatial translation symmetry, we expand the horizon radiative data in Killing frequency and spherical harmonics rather than spatial momenta. We show that the additional fall-off conditions imposed for the charge decomposition do not restrict the radiative master modes. Through canonical quantization of the horizon phase space, we express the soft charge in terms of the graviton mode operators. Only scalar-type gravitons contribute to it. Assuming supertranslation invariance of the scattering operator and the matching of charges at the bifurcation sphere, we derive the leading soft graviton theorem from the corresponding Ward identity. We further express Weinberg's soft graviton theorem in the same spherical-mode basis and with the same normalization. The two soft theorems agree up to an overall factor in $D=4$. For $D>4$, their angular dependence differs, and the soft-frequency dependence is dimension dependent at null infinity but not at the horizon.

The paper is organized as follows. In Section~\ref{sec:NHgravity}, we obtain the near-horizon solution space of linearized gravity in NU gauge. Section~\ref{sec:NHcharges} is devoted to the horizon charges and phase space. In Section~\ref{sec:NHrad}, we reconstruct the metric perturbations from the master fields and study the radiative fall-offs. In Section~\ref{sec:soft}, we derive the near-horizon soft graviton theorem and compare it with the flat-space result. We conclude in Section~\ref{sec:conclusion}. The modification of the stress tensor, the gauge-invariant formulation of gravitational perturbations and the flat-space soft graviton theorem in the spherical-mode basis are presented in Appendices~\ref{app:stress}, \ref{app:KI} and \ref{app:flatsoft}, respectively.

\section{Near-horizon linearized gravity in SdS spacetime}
\label{sec:NHgravity}
In this section, we solve the equations of linearized gravity coupled to a conserved stress tensor near the horizons of SdS spacetime in NU gauge. We obtain the near-horizon solution space with regular fall-offs and show that it admits gravitational news in any dimension $D>3$.
\subsection{Near-horizon linearized gravity and NU gauge}

In coordinates $(v,r,x^A)$ regular at either future horizon, the line element is

\begin{equation}
    \dd s^2=-F(r)\dd v^2+2H\dd v\dd r+r^2q_{AB}(x)\dd x^A\dd x^B,
    \label{eq:bg}
\end{equation}
where $q_{AB}$ is the metric of the unit sphere $S^{D-2}$ with $A,B=1,\ldots,D-2$. In terms of the mass parameter $M$ and the cosmological constant $\Lambda$, we have
\begin{equation}
    F(r)=1-\frac{M}{r^{D-3}}-\frac{2\Lambda r^2}{(D-1)(D-2)},\qquad M,\Lambda>0,\qquad H=\pm1.
\end{equation}
For generic $D>3$, two distinct positive roots exist if and only if
\begin{equation}
    M^2\Lambda^{D-3}<\frac{4}{(D-1)^2}\left(\frac{(D-2)(D-3)}{2}\right)^{D-3}.
\end{equation}
We denote these roots by $r_{\rm S}<r_{\rm dS}$, corresponding to the black-hole and cosmological horizons, respectively. In the limits $\Lambda\to0$ and $M\to0$, we recover Schwarzschild--Tangherlini and de Sitter spacetimes, respectively. The corresponding near-horizon soft graviton theorems have been studied in four dimensions~\cite{Mao:2024phf,Mao:2023dsy}.

\begin{figure}[t]
    \centering
    \includegraphics[width=0.8\textwidth]{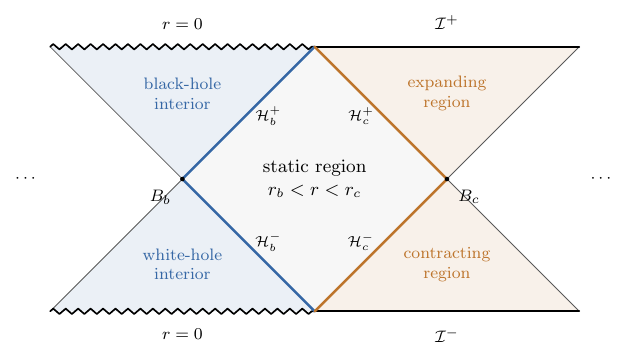}
    \caption{Penrose diagram of a region of nonextremal SdS spacetime. The black-hole and cosmological horizons are shown in blue and orange, respectively, with $r_b=r_{\rm S}$ and $r_c=r_{\rm dS}$. The central static region lies between the two horizons. The full extension repeats horizontally.}
    \label{fig:SdSblock}
\end{figure}

We use $v=t+Hr_*$, where $t$ is the static time and $\dd r_*/\dd r=1/F$. As shown in Figure~\ref{fig:SdSblock}, we take $H=+1$ for the future black-hole horizon and $H=-1$ for the future cosmological horizon.

The surface gravities of the two future horizons are
\begin{equation}
    \kappa=\frac{1}{2H}\left.\frac{\partial F}{\partial r}\right|_{r=r_I}>0,\qquad I\in\{\mathrm{S},\mathrm{dS}\}.
\end{equation}
For either horizon, we set $r_{\rm H}=r_I$ and define $\rho=r-r_{\rm H}$, so that
\begin{equation}
    F(r)=2H\kappa\rho+\mathcal O(\rho^2).
\end{equation}
In the static region, $\rho>0$ near $r_{\rm S}$ and $\rho<0$ near $r_{\rm dS}$. The corresponding past horizons are covered by $u=t-Hr_*$, with
\begin{equation}
    \dd s^2=-F(r)\dd u^2-2H\dd u\dd r+r^2q_{AB}\dd x^A\dd x^B.
    \label{eq:past}
\end{equation}

We use natural units with $8\pi G_D=1$. The Pauli--Fierz action for the metric perturbation $h_{\mu\nu}=g_{\mu\nu}-\bar g_{\mu\nu}$ on the SdS background is

\begin{align}
    S_{\rm PF}[h;\bar g]&=\frac12\int_{\mathcal M}\dd^Dx\sqrt{-\bar g}\Bigg[\frac14\bar\nabla_\rho h\,\bar\nabla^\rho h-\frac14\bar\nabla_\rho h_{\mu\nu}\,\bar\nabla^\rho h^{\mu\nu}\notag\\
    &\qquad+\frac12\bar\nabla_\rho h_{\mu\nu}\,\bar\nabla^\mu h^{\nu\rho}-\frac12\bar\nabla^\nu h\,\bar\nabla^\mu h_{\mu\nu}+\frac{\Lambda}{D-2}\left(h_{\mu\nu}h^{\mu\nu}-\frac12h^2\right)\Bigg].
    \label{eq:PF}
\end{align}
Here $\bar\nabla$ is the covariant derivative compatible with $\bar g_{\mu\nu}$, $h=\bar g^{\mu\nu}h_{\mu\nu}$, and indices are raised with the background metric. We couple the linearized gravitational field to an external source through
\begin{equation}
    S_{\mathrm{M}}=-\frac14\int_{\mathcal M}\dd^Dx\sqrt{-\bar g}\,h_{\mu\nu}T^{\mathrm m\,\mu\nu},
\end{equation}
where $T_{\mu\nu}^{\mathrm m}$ is a given conserved stress tensor satisfying $\bar\nabla^\mu T_{\mu\nu}^{\mathrm m}=0$. In these units, $T_{\mu\nu}^{\mathrm m}$ is minus twice the conventionally normalized matter stress tensor. Varying the total action with respect to $h_{\mu\nu}$ yields the Pauli--Fierz equations
\begin{equation}
    E_{\mu\nu}=T_{\mu\nu}^{\mathrm m},
    \label{eq:eom}
\end{equation}
where
\begin{align}
    E_{\mu\nu}={}&\bar\nabla_\mu\bar\nabla_\nu h+\bar\nabla^\rho\bar\nabla_\rho h_{\mu\nu}-\bar\nabla^\rho\bar\nabla_\mu h_{\nu\rho}-\bar\nabla^\rho\bar\nabla_\nu h_{\mu\rho}\notag\\
    &\qquad\qquad-\bar g_{\mu\nu}\left(\bar\nabla^\rho\bar\nabla_\rho h-\bar\nabla^\rho\bar\nabla^\sigma h_{\rho\sigma}\right)+\frac{4\Lambda}{D-2}\left(h_{\mu\nu}-\frac12\bar g_{\mu\nu}h\right).
\end{align}
The linearized Bianchi identity and the conservation of the stress tensor give
\begin{equation}
    \bar\nabla^\mu\left(E_{\mu\nu}-T_{\mu\nu}^{\mathrm m}\right)=0.
    \label{eq:bianchi}
\end{equation}
With the source held fixed, the total action, up to boundary terms, and the equations of motion \eqref{eq:eom} are invariant under
\begin{equation}
    \delta_\zeta h_{\mu\nu}=\bar\nabla_\mu\zeta_\nu+\bar\nabla_\nu\zeta_\mu.
\end{equation}

We impose the NU gauge
\begin{equation}
    h_{rr}=h_{rA}=h_{rv}=0,
    \label{eq:NU}
\end{equation}
and, following \cite{Mao:2023dsy,Mao:2024phf}, set the radial components of the stress tensor to zero,
\begin{equation}
    T_{rr}^{\mathrm m}=T_{rA}^{\mathrm m}=T_{rv}^{\mathrm m}=0.
    \label{eq:Tr0}
\end{equation}
The conservation of the stress tensor further implies $q^{AB}T_{AB}^{\mathrm m}=0$.

We decompose the metric perturbation as
\begin{equation}
    h_{\mu\nu}=\begin{pmatrix}
        C(v,\rho,x)&0&U_B(v,\rho,x)\\
        0&0&0\\
        U_A&0&N_{AB}(v,\rho,x)+\dfrac{q_{AB}}{D-2}T(v,\rho,x)
    \end{pmatrix},\qquad q^{AB}N_{AB}=0.
    \label{eq:hdec}
\end{equation}
Here $C$ and $U_A$ are mass and angular momentum aspects of the linearized gravitational field, respectively, $T=q^{AB}h_{AB}$ is the angular trace, and $N_{AB}$ is the tracefree angular perturbation. We assume that both the metric perturbation and the stress tensor are smooth at the horizon. 

A residual diffeomorphism preserves the NU gauge \eqref{eq:NU} if $\mathcal L_\zeta\bar g_{r\mu}=0$. Denoting the covariant derivative compatible with $q_{AB}$ by $D_A$, we obtain
\begin{equation}
    \partial_r\zeta^v=0,\qquad r^2q_{AB}\partial_r\zeta^B=-H D_A\zeta^v,\qquad \partial_r\zeta^r=-\partial_v\zeta^v.
\end{equation}
Integration gives
\begin{equation}
    \zeta^v=\mathcal X(v,x),\qquad \zeta^r=\mathcal Z(v,x)-\rho\,\partial_v\mathcal X(v,x),\qquad \zeta^A=\mathcal W^A(v,x)+\frac{H}{r}D^A\mathcal X(v,x).
    \label{eq:residual}
\end{equation}
Here $\mathcal X$ and $\mathcal Z$ are arbitrary scalars, and $\mathcal W^A$ is an arbitrary angular vector. The remaining metric components transform as
\begin{align}
    &\delta_\zeta C=-(\partial_r F)\left(\mathcal Z-\rho\,\partial_v\mathcal X\right)-2F\,\partial_v\mathcal X+2H\left(\partial_v\mathcal Z-\rho\,\partial_v^2\mathcal X\right),\label{eq:deltaC}\\
    &\delta_\zeta U_A=r^2\partial_v\mathcal W_A-FD_A\mathcal X+HD_A\mathcal Z+Hr_{\mathrm H}D_A\partial_v\mathcal X,\label{eq:deltaU}\\
    &\delta_\zeta T=2(D-2)r\left(\mathcal Z-\rho\,\partial_v\mathcal X\right)+2r^2D_A\mathcal W^A+2HrD^2\mathcal X,\label{eq:deltaT}\\
    &\delta_\zeta N_{AB}=r^2\left(D_A\mathcal W_B+D_B\mathcal W_A-\frac{2}{D-2}q_{AB}D_C\mathcal W^C\right)\notag\\
    &\qquad\qquad\qquad\qquad\qquad\qquad\qquad+2Hr\left(D_AD_B\mathcal X-\frac{q_{AB}}{D-2}D^2\mathcal X\right).
    \label{eq:deltaN}
\end{align}
Here $\mathcal W_A=q_{AB}\mathcal W^B$ and $D^2=D_AD^A$. The residual gauge transformations commute in the linearized theory.~\cite{Barnich:2001jy}

\subsection{Near-horizon fall-offs and solution space}
\label{sec:hierarchy}

We use $\rho$ as the radial coordinate, with $r=r(\rho)$, and expand the fields defined in \eqref{eq:hdec} as
\begin{align}
    C(v,\rho,x)&=\sum_{n=0}^{\infty}\rho^n C^{(n)}(v,x),&
    U_A(v,\rho,x)&=\sum_{n=0}^{\infty}\rho^n U_A^{(n)}(v,x),\\
    T(v,\rho,x)&=\sum_{n=0}^{\infty}\rho^n T^{(n)}(v,x),&
    N_{AB}(v,\rho,x)&=\sum_{n=0}^{\infty}\rho^n N_{AB}^{(n)}(v,x),
\end{align}
and the matter stress tensor as
\begin{equation}
    T_{\mu\nu}^{\mathrm m}(v,\rho,x)=\sum_{n=0}^{\infty}\rho^n T_{\mu\nu}^{\mathrm m(n)}(v,x).
\end{equation}

Following the standard Bondi hierarchy, we first consider the hypersurface equations, which remain homogeneous due to \eqref{eq:Tr0}. The simplest hypersurface equation reads
\begin{equation}
    E_{\rho\rho}=\frac{1}{r}\partial_\rho^2\left(\frac{T}{r}\right)=0,
    \label{eq:rr}
\end{equation}
which fixes the radial dependence of the trace field $T$ as
\begin{equation}
    T=T^{(0)}+\rho T^{(1)}+\rho^2\left(\frac{T^{(1)}}{r_{\rm H}}-\frac{T^{(0)}}{r_{\rm H}^2}\right),
    \label{eq:Tsol}
\end{equation}
where $T^{(0)}$ and $T^{(1)}$ are arbitrary functions of $(v,x)$.

Next, the angular hypersurface equations read
\begin{equation}
    E_{\rho A}=-\frac{1}{Hr^{D-2}}\partial_\rho\left[r^D\partial_\rho\left(\frac{U_A}{r^2}\right)\right]-\partial_\rho\left[\frac{1}{r^2}\left(D^BN_{AB}-\frac{D-3}{D-2}D_AT\right)\right]=0.
    \label{eq:rA}
\end{equation}
With $N_{AB}$ and $T$ given, we obtain the exact radial solution for $U_A$ as
\begin{align}
    U_A(v,\rho,x)&={}r^2\Bigg[\frac{U_A^{(0)}}{r_{\rm H}^2}+\int_0^\rho\frac{\dd\rho'}{r(\rho')^D}\Bigg\{r_{\rm H}^{D-2}\left(U_A^{(1)}-\frac{2U_A^{(0)}}{r_{\rm H}}\right)\notag\\
    &-H\int_0^{\rho'}\dd\rho''\,r(\rho'')^{D-2}\partial_{\rho''}\left[\frac{D^BN_{AB}(v,\rho'',x)-\frac{D-3}{D-2}D_AT(v,\rho'',x)}{r(\rho'')^2}\right]\Bigg\}\Bigg].
\end{align}
Here $U_A^{(0)}$ and $U_A^{(1)}$ are two radial integration functions. $U_A^{(0)}$ is arbitrary, while the evolution of $U_A^{(1)}$ is determined by the supplementary equation \eqref{eq:vA0}. All higher-order coefficients $U_A^{(n)}$ with $n\geq2$ are fixed by \eqref{eq:rA}. In particular, we have
\begin{align}
    U_A^{(2)}={}&\frac{D-3}{r_{\rm H}^2}U_A^{(0)}-\frac{D-4}{2r_{\rm H}}U_A^{(1)}\notag\\
    &+\frac{H}{2r_{\rm H}^3}\left[2D^BN_{AB}^{(0)}-r_{\rm H}D^BN_{AB}^{(1)}-\frac{D-3}{D-2}\left(2D_AT^{(0)}-r_{\rm H}D_AT^{(1)}\right)\right].
\end{align}

Using \eqref{eq:rr}, the last hypersurface equation reads
\begin{align}
    E_{\rho v}={}&\frac{D-2}{Hr}\left(\partial_\rho C+\frac{D-3}{r}C\right)+\frac{D^A\partial_\rho U_A}{r^2}+\frac{2(D-3)}{r^3}D^AU_A\notag\\
    &-\frac{H}{r^4}\left(\frac{D-3}{D-2}D^2T-D^AD^BN_{AB}\right)-\frac{(D-3)HF}{r^3}\left(\partial_\rho T-\frac{T}{r}\right)\notag\\
    &-\frac{\partial_\rho F}{2Hr^2}\partial_\rho T-\frac{2H\Lambda}{(D-2)r^2}T-\frac{\partial_\rho\partial_v T}{r^2}-\frac{D-4}{r^3}\partial_v T,
\end{align}
which fixes the radial dependence of $C$. Integrating this equation, we obtain $C$ in terms of $U_A$, $T$ and $N_{AB}$ as
\begin{align}
    C(v,\rho,x)={}&\left(\frac{r_{\rm H}}{r}\right)^{D-3}C^{(0)}(v,x)-\frac{H}{(D-2)r^{D-3}}\int_0^\rho\dd\rho'\,r^{D-2}\notag\\
    &\times\Bigg[\frac{D^A\partial_{\rho'} U_A}{r^2}+\frac{2(D-3)}{r^3}D^AU_A-\frac{H}{r^4}\left(\frac{D-3}{D-2}D^2T-D^AD^BN_{AB}\right)\notag\\
    &\qquad-\frac{(D-3)HF}{r^3}\left(\partial_{\rho'} T-\frac{T}{r}\right)-\frac{\partial_{\rho'} F}{2Hr^2}\partial_{\rho'} T-\frac{2H\Lambda}{(D-2)r^2}T\notag\\
    &\qquad-\frac{\partial_{\rho'}\partial_v T}{r^2}-\frac{D-4}{r^3}\partial_v T\Bigg],
\end{align}
where all quantities in the integrand are evaluated at $\rho'$. The evolution of the integration function $C^{(0)}(v,x)$ is determined by the supplementary equation \eqref{eq:vv0}. At first order, we have
\begin{align}
    C^{(1)}={}&-\frac{D-3}{r_{\rm H}}C^{(0)}-\frac{H}{(D-2)r_{\rm H}}D^AU_A^{(1)}-\frac{2H(D-3)}{(D-2)r_{\rm H}^2}D^AU_A^{(0)}\notag\\
    &+\frac{1}{(D-2)r_{\rm H}^3}\left(\frac{D-3}{D-2}D^2T^{(0)}-D^AD^BN_{AB}^{(0)}\right)\notag\\
    &+\frac{H\kappa}{(D-2)r_{\rm H}}T^{(1)}+\frac{2\Lambda}{(D-2)^2r_{\rm H}}T^{(0)}\notag\\
    &+\frac{H}{(D-2)r_{\rm H}}\partial_v T^{(1)}+\frac{H(D-4)}{(D-2)r_{\rm H}^2}\partial_v T^{(0)}.
    \label{eq:C1}
\end{align}
We now consider the angular equations, which are decomposed as
\begin{equation}
    E_{AB}=E_{AB}^{\mathrm{TF}}+\frac{q_{AB}}{D-2}E,\qquad E=q^{AB}E_{AB}.
\end{equation}
The tracefree part gives the standard equations
\begin{align}
   E_{AB}^{\mathrm{TF}}={}&F\partial_\rho^2 N_{AB}+\left(\partial_\rho F-\frac{(6-D)F}{r}\right)\partial_\rho N_{AB}\notag\\
    &+\left(\frac{4F}{r^2}+\frac{4\Lambda}{D-2}\right)N_{AB}+\frac{2}{H}\partial_\rho\partial_v N_{AB}-\frac{6-D}{Hr}\partial_v N_{AB}\notag\\
    &-\frac{2}{H}\left(D_{(A}\partial_\rho U_{B)}-\frac{q_{AB}}{D-2}D^C\partial_\rho U_C\right)\notag\\
    &-\frac{2(D-4)}{Hr}\left(D_{(A}U_{B)}-\frac{q_{AB}}{D-2}D^CU_C\right)\notag\\
    &-\frac{2}{r^2}\left(D^CD_{(A}N_{B)C}-\frac12 D^2N_{AB}-\frac{q_{AB}}{D-2}D^CD^EN_{CE}\right)\notag\\
    &+\frac{D-4}{(D-2)r^2}\left(D_AD_BT-\frac{q_{AB}}{D-2}D^2T\right).
    \label{eq:EABtf}
\end{align}
Using \eqref{eq:rr}, the trace reads
\begin{align}
    E={}&(D-2)r^2\partial_\rho^2 C+2(D-2)(D-3)r\partial_\rho C+(D-2)(D-3)(D-4)C\notag\\
    &+\frac{2(D-3)}{H}\left(D^A\partial_\rho U_A+\frac{D-4}{r}D^AU_A\right)+\frac{D-4}{r^2}D^AD^BN_{AB}\notag\\
    &-\frac{(D-3)(D-4)}{(D-2)r^2}D^2T-\frac{(D-3)(D-4)F}{r}\left(\partial_\rho T-\frac{T}{r}\right)\notag\\
    &-(D-3)(\partial_\rho F)\partial_\rho T+\left(\frac{(D-2)\partial_\rho F}{r}-\frac{2(D-4)\Lambda}{D-2}\right)T\notag\\
    &-\frac{D-3}{H}\left(2\partial_\rho\partial_v T+\frac{D-6}{r}\partial_v T\right).
\end{align}
The trace equation is not independent. With \eqref{eq:rr} satisfied, the radial component of the Bianchi identity \eqref{eq:bianchi} gives
\begin{equation}
    E=\frac{r^3}{H}\left(\partial_\rho E_{\rho v}+\frac{D-2}{r}E_{\rho v}\right)+rD^AE_{\rho A}.
\end{equation}
Hence the trace equation $E=q^{AB}T_{AB}^{\mathrm m}=0$ follows from the hypersurface equations.

The leading-order standard equations \eqref{eq:EABtf} give
\begin{align}
    (\partial_v+\kappa) N_{AB}^{(1)}={}&\frac{6-D}{2r_{\rm H}}\partial_v N_{AB}^{(0)}-\frac{2H\Lambda}{D-2}N_{AB}^{(0)}+\frac{D-4}{r_{\rm H}}\left(D_{(A}U_{B)}^{(0)}-\frac{q_{AB}}{D-2}D^CU_C^{(0)}\right)\notag\\
    &+\frac{H}{r_{\rm H}^2}\left(D^CD_{(A}N_{B)C}^{(0)}-\frac12D^2N_{AB}^{(0)}-\frac{q_{AB}}{D-2}D^CD^EN_{CE}^{(0)}\right)+D_{(A}U_{B)}^{(1)}\notag\\
    &-\frac{q_{AB}}{D-2}D^CU_C^{(1)}-\frac{H(D-4)}{2(D-2)r_{\rm H}^2}\left(D_AD_BT^{(0)}-\frac{q_{AB}}{D-2}D^2T^{(0)}\right)\notag\\
    &+\frac{H}{2}T_{AB}^{\mathrm m(0)}.
    \label{eq:N1}
\end{align}
$N_{AB}^{(0)}$ is arbitrary, while the evolution of $N_{AB}^{(1)}$ is determined by \eqref{eq:N1}. Similarly, the evolution of all higher-order coefficients $N_{AB}^{(n)}$ with $n\geq2$ is determined by \eqref{eq:EABtf} at higher orders. The gravitational news is defined by \begin{equation}
    \mathcal N_{AB}\equiv\partial_v N_{AB}^{(0)}.
\end{equation}.

Finally, we consider the supplementary equations. The $vA$ components read
\begin{align}
    E_{vA}={}&-\frac{1}{H}\left(D_A\partial_\rho C+\frac{D-4}{r}D_AC\right)+F\partial_\rho^2 U_A+\frac{(D-4)F}{r}\partial_\rho U_A\notag\\
    &+2\left(\frac{\partial_\rho F}{r}+\frac{2\Lambda}{D-2}-\frac{D-3}{2r^2}\right)U_A-\frac{2}{Hr}\partial_v U_A+\frac{1}{H}\partial_\rho\partial_v U_A\notag\\
    &-\frac{1}{r^2}\left(D^B\partial_v N_{AB}-\frac{D-3}{D-2}D_A\partial_v T-D^2U_A+D_AD^BU_B\right).
    \label{eq:vA}
\end{align}
Substituting \eqref{eq:C1} into \eqref{eq:vA} at leading order, we obtain the evolution equation for $U_A^{(1)}$ as
\begin{align}
    \partial_v U_A^{(1)}={}&\frac{2}{r_{\rm H}}\partial_v U_A^{(0)}-\frac{1}{r_{\rm H}}D_AC^{(0)}-\frac{H}{(D-2)r_{\rm H}}D_AD^BU_B^{(1)}+\frac{H}{r_{\rm H}^2}\left(D^B\partial_v N_{AB}^{(0)}-D^2U_A^{(0)}\right)\notag\\
    &-\frac{H(D-4)}{(D-2)r_{\rm H}^2}D_AD^BU_B^{(0)}-\left(\frac{4\kappa}{r_{\rm H}}+\frac{4H\Lambda}{D-2}-\frac{H(D-3)}{r_{\rm H}^2}\right)U_A^{(0)}\notag\\
    &+\frac{1}{(D-2)r_{\rm H}^3}D_A\left(\frac{D-3}{D-2}D^2T^{(0)}-D^BD^CN_{BC}^{(0)}\right)\notag\\
    &+\frac{H}{(D-2)r_{\rm H}}D_A\left(\partial_v T^{(1)}+\kappa T^{(1)}\right)\notag\\
    &+\frac{2\Lambda}{(D-2)^2r_{\rm H}}D_AT^{(0)}-\frac{H}{(D-2)r_{\rm H}^2}D_A\partial_v T^{(0)}+H T_{vA}^{\mathrm m(0)}.
    \label{eq:vA0}
\end{align}
Similarly, the leading $vv$ equation gives the evolution equation for $C^{(0)}$
\begin{align}
    \partial_v C^{(0)}={}&\frac{H}{(D-2)r_{\rm H}}\left[D^2C^{(0)}+2\left(\kappa -\partial_v \right)D^AU_A^{(0)}+\partial_v^2 T^{(0)}-\kappa\partial_v T^{(0)}-r_{\rm H}^2T_{vv}^{\mathrm m(0)}\right].
    \label{eq:vv0}
\end{align}

Once the hypersurface equations and the angular equations are satisfied, the Bianchi identity \eqref{eq:bianchi} gives
\begin{align}
    \partial_\rho\left[r^{D-2}\left(E_{vA}-T_{vA}^{\mathrm m}\right)\right]&=0,\notag\\
    \partial_\rho\left[r^{D-2}\left(E_{vv}-T_{vv}^{\mathrm m}\right)\right]&=-Hr^{D-4}D^A\left(E_{vA}-T_{vA}^{\mathrm m}\right).
\end{align}
Hence the supplementary equations are satisfied at all orders in $\rho$ provided that \eqref{eq:vA0} and \eqref{eq:vv0} are satisfied.

The hypersurface equations determine the radial behavior of $T$, $U_A$ and $C$, while the supplementary equations govern the time evolution of $U_A^{(1)}$ and $C^{(0)}$, leaving $T^{(0)}$, $T^{(1)}$ and $U_A^{(0)}$ arbitrary. The standard equations govern the time evolution of $N_{AB}^{(n)}$ with $n\geq1$, leaving the radiative data $N_{AB}^{(0)}$ arbitrary. The near-horizon solution space is parametrized by the arbitrary fields $T^{(0)}$, $T^{(1)}$, $U_A^{(0)}$ and $N_{AB}^{(0)}$, together with the initial data for $C^{(0)}$, $U_A^{(1)}$ and $N_{AB}^{(n)}$ with $n\geq1$.

\section{Horizon charges and phase space}
\label{sec:NHcharges}
We first derive the near-horizon surface charges and their algebra. By imposing further fall-off conditions, we obtain a decomposition of the supertranslation charge into a soft part linear in the news $\mathcal N_{AB}$ and a hard part depending only on the $vv$ and $vA$ components of the matter stress tensor. Such a charge decomposition has already been obtained both at null infinity and near horizons in four-dimensional linearized gravity \cite{Mao:2023dsy,Mao:2024phf}. We also derive the horizon symplectic form and the corresponding canonical relations.
\subsection{Residual gauge symmetry and charge decomposition}
\label{sec:charges}

For linearized Einstein gravity, the surface charge associated with a residual gauge transformation $\zeta$ is given by \cite{Barnich:2001jy}
\begin{equation}
    Q_\zeta=2Hr_{\rm H}^{D-2}\int_{S^{D-2}}\dd\Omega_{D-2}\,k_\zeta^{vr},
\end{equation}
where $k_\zeta^{vr}$ is given by
\begin{align}
    2k_\zeta^{vr}={}&h^{\lambda[v}\bar\nabla_\lambda\zeta^{r]}-\zeta^\lambda\bar\nabla^{[v}h^{r]}{}_\lambda-\frac12h\bar\nabla^{[v}\zeta^{r]}+\zeta^{[v}\bar\nabla_\lambda h^{r]\lambda}-\zeta^{[v}\bar\nabla^{r]}h.
\end{align}
Inserting the near-horizon symmetry \eqref{eq:residual} and the equations of motion obtained in Section~\ref{sec:hierarchy}, we obtain
\begin{align}
    Q_\zeta=Hr_{\rm H}^{D-2}&\int_{S^{D-2}}\dd\Omega_{D-2}\Bigg[\frac{D-2}{2r_{\rm H}}\mathcal X C^{(0)}+\mathcal W^A\left(\frac{U_A^{(0)}}{r_{\rm H}}-\frac12U_A^{(1)}\right)-\frac{H}{2r_{\rm H}}U_A^{(1)}D^A\mathcal X\notag\\
    &+\frac{\mathcal Z}{2Hr_{\rm H}^3}\left(r_{\rm H}T^{(1)}-T^{(0)}\right)+\frac{T^{(0)}\partial_v\mathcal X-\mathcal X\partial_v T^{(0)}}{2Hr_{\rm H}^2}+\frac{H\kappa}{2r_{\rm H}^2}\mathcal X T^{(0)}\Bigg].
    \label{eq:Qzeta}
\end{align}
The supertranslation and superrotation charges are associated with $\mathcal X$ and the angular vector $\mathcal W^A$, respectively.
The charge algebra of the linearized theory is defined by
\begin{equation}
    [Q_{\zeta_1},Q_{\zeta_2}]\equiv\delta_{\zeta_2}Q_{\zeta_1}=K_{\zeta_1,\zeta_2}.
\end{equation}
Using the transformation laws \eqref{eq:deltaC}--\eqref{eq:deltaN}, we obtain
\begin{align}
    K_{\zeta_1,\zeta_2}=Hr_{\rm H}^{D-2}\int_{S^{D-2}}\dd\Omega_{D-2}\Bigg[&\frac{D-2}{Hr_{\rm H}}\mathcal Z_2\partial_v\mathcal X_1+\frac{H}{r_{\rm H}}\mathcal Z_1D_A\mathcal W_2^A+H\left(\partial_v\mathcal X_1+\kappa\mathcal X_1\right)D_A\mathcal W_2^A\notag\\
    &+\frac{1}{r_{\rm H}}\partial_v\mathcal X_1D^2\mathcal X_2-(1\leftrightarrow2)\Bigg].
    \label{eq:Qalg}
\end{align}

To obtain the soft and hard parts of the supertranslation charge, we impose the fall-off condition
\begin{equation}
    T=\mathcal O(\rho^2),
    \label{eq:T0}
\end{equation}
which sets $T=0$ according to \eqref{eq:Tsol}. To preserve this fall-off condition, the symmetry parameters must satisfy
\begin{equation}
    D_A\mathcal W^A=(D-2)\partial_v\mathcal X,\qquad \mathcal Z=-r_{\rm H}\partial_v\mathcal X-\frac{H}{D-2}D^2\mathcal X.
    \label{eq:resT}
\end{equation}
A pure supertranslation is generated by $\mathcal X=f(x)$ and $\mathcal W^A=0$. The corresponding charge on a constant-$v$ cut of the horizon is
\begin{equation}
    Q_f(v)=\frac{Hr_{\rm H}^{D-3}}{2}\int_{S^{D-2}}\dd\Omega_{D-2}\,f\left[(D-2)C^{(0)}+HD^AU_A^{(1)}\right].
    \label{eq:Qf}
\end{equation}
Using the supplementary equations \eqref{eq:vA0} and \eqref{eq:vv0}, we obtain
\begin{align}
    &\partial_v\left[(D-2)C^{(0)}+HD^AU_A^{(1)}\right]={}\frac{1}{r_{\rm H}^2}D^AD^B\mathcal N_{AB}+D^AT_{vA}^{\mathrm m(0)}-Hr_{\rm H}T_{vv}^{\mathrm m(0)}\notag\\
    &\qquad\qquad\qquad\qquad\qquad+HD^2\left(C^{(1)}+\frac{D-3}{r_{\rm H}}C^{(0)}\right)-\left(\frac{2H\kappa}{r_{\rm H}}+\frac{4\Lambda}{D-2}\right)D^AU_A^{(0)}.
    \label{eq:dQf}
\end{align}
The first line has the desired form for the soft and hard contributions to the supertranslation charge. The second line vanishes if we impose the further fall-off condition
\begin{equation}
    HD_A\left(C^{(1)}+\frac{D-3}{r_{\rm H}}C^{(0)}\right)-\left(\frac{2H\kappa}{r_{\rm H}}+\frac{4\Lambda}{D-2}\right)U_A^{(0)}=0.
    \label{eq:bcU}
\end{equation}
For $D=4$ and either $M\to0$ or $\Lambda\to0$, this condition reduces to the near-horizon conditions imposed in \cite{Mao:2023dsy, Mao:2024phf}.

To preserve \eqref{eq:bcU}, the symmetry parameters satisfying \eqref{eq:resT} are further constrained by
\begin{align}
    0={}&\left(2H\kappa r_{\rm H}+\frac{4\Lambda r_{\rm H}^2}{D-2}\right)\partial_v\mathcal W_A\notag\\
    &+2(D-2)D_A\partial_v^2\mathcal X+\frac{2H(D-3)}{r_{\rm H}}D_A\partial_v\mathcal X+\frac{2H(D-3)}{(D-2)r_{\rm H}}D_AD^2\partial_v\mathcal X.
\end{align}
A pure supertranslation satisfies this constraint for an arbitrary function $f(x)$. The supertranslation charge algebra is Abelian.

With the fall-off condition \eqref{eq:bcU} and assuming that $Q_f$ vanishes at the future endpoint, we integrate \eqref{eq:dQf} over $\mathcal H^+$ and obtain
\begin{equation}
    -Q_f\big|_{\mathcal B}=Q_f^{\mathrm S}+Q_f^{\mathrm H},
    \label{eq:split}
\end{equation}
where $\mathcal B$ is the bifurcation sphere, and the soft and hard charges are respectively given by
\begin{align}
    Q_f^{\mathrm S}&=\frac{Hr_{\rm H}^{D-5}}{2}\int_{\mathcal H^+}\dd v\,\dd\Omega_{D-2}\,fD^AD^B\mathcal N_{AB},
    \label{eq:QS}\\
    Q_f^{\mathrm H}&=-\frac{r_{\rm H}^{D-2}}{2}\int_{\mathcal H^+}\dd v\,\dd\Omega_{D-2}\,f\left(T_{vv}^{\mathrm m(0)}-\frac{H}{r_{\rm H}}D^AT_{vA}^{\mathrm m(0)}\right).
    \label{eq:QHgen}
\end{align}
For the hard part of the charge, we further use the freedom in modifying the stress tensor to set $T_{vA}^{\mathrm m(0)}=0$, as described in Appendix~\ref{app:stress}.  Here we are interested in the case where the hard charge takes a similar form to that at null infinity~\cite{He:2014laa},
\begin{equation}
    Q_f^{\mathrm H}=-\frac{r_{\rm H}^{D-2}}{2}\int_{\mathcal H^+}\dd v\,\dd\Omega_{D-2}\,fT_{vv}^{\mathrm m(0)}.
    \label{eq:QH}
\end{equation}

\subsection{Near-horizon phase space}
\label{sec:phase}

With the fall-off conditions imposed in the previous subsection, the trace of the metric perturbation vanishes. The symplectic potential derived from the Pauli--Fierz action \eqref{eq:PF} is
\begin{equation}
    \Theta^\mu(h;\delta h)=-\frac14\bar\nabla^\mu h^{\alpha\beta}\delta h_{\alpha\beta}+\frac12\bar\nabla^\alpha h^{\beta\mu}\delta h_{\alpha\beta}.
\end{equation}
Inserting the near-horizon solutions, we obtain the radial component of the symplectic potential on the horizon
\begin{align}
    \left.\Theta^r\right|_{\mathcal H^+}={}&-\frac{H}{4r_{\rm H}^4}\mathcal N^{AB}\delta N_{AB}^{(0)}+\frac{H}{2r_{\rm H}^4}D^AU^{B(0)}\delta N_{AB}^{(0)}+\frac{1}{2r_{\rm H}^2}\left(U^{A(1)}-\frac{2}{r_{\rm H}}U^{A(0)}\right)\delta U_A^{(0)}.
    \label{eq:symplecticint}
\end{align}
The symplectic form on $\mathcal H^+$ is given by~\cite{Iyer:1994ys}
\begin{equation}
    \Omega_{\mathcal H^+}=-Hr_{\rm H}^{D-2}\int_{\mathcal H^+}\dd v\,\dd\Omega_{D-2}\,\delta\Theta^r.
\end{equation}
Substituting \eqref{eq:symplecticint} and integrating by parts on the sphere, we obtain
\begin{align}
    \Omega_{\mathcal H^+}=\frac{r_{\rm H}^{D-6}}{4}\int_{\mathcal H^+}\dd v\,\dd\Omega_{D-2}\Big[&\delta\mathcal N^{AB}\wedge\delta N_{AB}^{(0)}\notag\\
    &-2\delta\left(Hr_{\rm H}^2U^{A(1)}+D_BN^{AB(0)}\right)\wedge\delta U_A^{(0)}\Big].
    \label{eq:Omega}
\end{align}
From \eqref{eq:C1} with $T=0$, we have
\begin{align}
    D_A\left(Hr_{\rm H}^2U^{A(1)}+D_BN^{AB(0)}\right)={}&-(D-2)r_{\rm H}^3\left(C^{(1)}+\frac{D-3}{r_{\rm H}}C^{(0)}\right)\notag\\
    &\qquad\qquad\qquad\qquad-2H(D-3)r_{\rm H}D^AU_A^{(0)}.
    \label{eq:divUN}
\end{align}
The fall-off condition \eqref{eq:bcU} implies that $U_A^{(0)}$ is a gradient, since on the nonextremal SdS background
\begin{equation}
    \frac{2H\kappa}{r_{\rm H}}+\frac{4\Lambda}{D-2}=\frac{D-3}{r_{\rm H}^2}+\frac{2\Lambda}{D-2}>0.
\end{equation}
Using \eqref{eq:bcU} and \eqref{eq:divUN}, the second term in \eqref{eq:Omega} vanishes after integration over the sphere due to the self-adjointness of $D^2$. Thus, the symplectic form reduces to
\begin{equation}
    \Omega_{\mathcal H^+}^{\mathrm{rad}}=\frac{r_{\rm H}^{D-6}}{4}\int_{\mathcal H^+}\dd v\,\dd\Omega_{D-2}\,\delta\mathcal N^{AB}\wedge\delta N_{AB}^{(0)}.
    \label{eq:OmegaRad}
\end{equation}
Inverting the symplectic form on the space of symmetric traceless tensors and excluding the $v$-independent zero mode, we obtain the canonical relation
\begin{equation}
    \left\{\mathcal N_{AB}(v,x),N_{CD}^{(0)}(v',x')\right\}_{\mathrm{rad}}=-\frac{2}{r_{\rm H}^{D-6}}\left(q_{A(C}q_{D)B}-\frac{q_{AB}q_{CD}}{D-2}\right)\delta(v-v')\delta_{D-2}(x,x').
    \label{eq:PBgrav}
\end{equation}
Here $\delta_{D-2}(x,x')$ is the delta function on the unit sphere.

Using only the radiative bracket \eqref{eq:PBgrav}, the soft charge \eqref{eq:QS} formally gives
\begin{equation}
    \left\{N_{AB}^{(0)},Q_f^{\mathrm S}\right\}_{\mathrm{rad}}=Hr_{\rm H}\left(D_AD_Bf-\frac{q_{AB}}{D-2}D^2f\right),
\end{equation}
which is half of the supertranslation transformation obtained from \eqref{eq:deltaN}. The missing contribution comes from the endpoint modes \cite{He:2019pll}. Assuming that $N_{AB}^{(0)}$ has finite limits at both ends of $\mathcal H^+$ and that the news is integrable, we define
\begin{align}
    \Delta N_{AB}&=\int_{-\infty}^{+\infty}\dd v\,\mathcal N_{AB}=N_{AB}^{(0)}(+\infty,x)-N_{AB}^{(0)}(-\infty,x),\notag\\
    N_{AB}^{\mathrm{av}}&=\frac12\left[N_{AB}^{(0)}(+\infty,x)+N_{AB}^{(0)}(-\infty,x)\right],\qquad \bar N_{AB}=N_{AB}^{(0)}-N_{AB}^{\mathrm{av}}.
    \label{eq:Nend}
\end{align}
The symplectic form on the extended phase space is
\begin{align}
    \Omega_{\mathcal H^+}^{\mathrm{ext}}=\frac{r_{\rm H}^{D-6}}{4}\Bigg[&\int_{\mathcal H^+}\dd v\,\dd\Omega_{D-2}\,\delta\mathcal N^{AB}\wedge\delta\bar N_{AB}+\int_{S^{D-2}}\dd\Omega_{D-2}\,\delta\Delta N^{AB}\wedge\delta N_{AB}^{\mathrm{av}}\Bigg].
    \label{eq:OmegaExt}
\end{align}
Under a pure supertranslation from \eqref{eq:deltaN}
\begin{equation}
    \delta_fN_{AB}^{\mathrm{av}}=2Hr_{\rm H}\left(D_AD_Bf-\frac{q_{AB}}{D-2}D^2f\right),\qquad \delta_f\bar N_{AB}=\delta_f\Delta N_{AB}=0.
\end{equation}
Contracting \eqref{eq:OmegaExt} with this transformation gives
\begin{equation}
    \Omega_{\mathcal H^+}^{\mathrm{ext}}(\delta,\delta_f)=\frac{Hr_{\rm H}^{D-5}}{2}\int_{S^{D-2}}\dd\Omega_{D-2}\,fD^AD^B\delta\Delta N_{AB}=\delta Q_f^{\mathrm S}.
    \label{eq:dQS}
\end{equation}
The soft charge therefore generates supertranslations on the extended phase space,
\begin{equation}
    \left\{N_{AB}^{(0)},Q_f^{\mathrm S}\right\}=2Hr_{\rm H}\left(D_AD_Bf-\frac{q_{AB}}{D-2}D^2f\right).
\end{equation}

For the hard sector, we consider a massless complex scalar field $\phi$ on the SdS background with the free action
\begin{equation}
    S_\phi=-\int_{\mathcal M}\dd^Dx\sqrt{-\bar g}\,\bar\nabla_\mu\phi^*\bar\nabla^\mu\phi.
\end{equation}
The corresponding stress tensor, in our normalization, is
\begin{equation}
    \widetilde T_{\mu\nu}^{\mathrm m}=-2\left(\partial_\mu\phi^*\partial_\nu\phi+\partial_\nu\phi^*\partial_\mu\phi-\bar g_{\mu\nu}\bar\nabla_\alpha\phi^*\bar\nabla^\alpha\phi\right).
\end{equation}
With the regular fall-off $\phi=\phi^{(0)}(v,x)+\mathcal O(\rho)$ and the modification of the stress tensor described in Appendix~\ref{app:stress}, we have
\begin{equation}
    T_{vv}^{\mathrm m(0)}=-4\partial_v\phi^{(0)*}\partial_v\phi^{(0)},\qquad T_{vA}^{\mathrm m(0)}=0.
\end{equation}
The hard charge \eqref{eq:QH} becomes
\begin{equation}
    Q_f^{\mathrm H}=2r_{\rm H}^{D-2}\int_{\mathcal H^+}\dd v\,\dd\Omega_{D-2}\,f\partial_v\phi^{(0)*}\partial_v\phi^{(0)}.
\end{equation}
The symplectic potential of the scalar field is
\begin{equation}
    \Theta_\phi^\mu=-\bar\nabla^\mu\phi^*\delta\phi-\bar\nabla^\mu\phi\delta\phi^*.
\end{equation}
The corresponding symplectic form on the horizon is
\begin{equation}
    \Omega_{\mathcal H^+}^{\phi}=r_{\rm H}^{D-2}\int_{\mathcal H^+}\dd v\,\dd\Omega_{D-2}\left(\delta\partial_v\phi^{(0)*}\wedge\delta\phi^{(0)}+\delta\partial_v\phi^{(0)}\wedge\delta\phi^{(0)*}\right).
\end{equation}
Assuming sufficient decay of the scalar field at both endpoints, we obtain the canonical relations
\begin{align}
    \left\{\partial_v\phi^{(0)}(v,x),\phi^{(0)*}(v',x')\right\}&=-\frac{1}{2r_{\rm H}^{D-2}}\delta(v-v')\delta_{D-2}(x,x'),\notag\\
    \left\{\partial_v\phi^{(0)}(v,x),\phi^{(0)}(v',x')\right\}&=0,
\end{align}
and their complex conjugates. The hard charge generates the transformations
\begin{equation}
    \left\{\phi^{(0)},Q_f^{\mathrm H}\right\}=f\partial_v\phi^{(0)},\qquad \left\{\phi^{(0)*},Q_f^{\mathrm H}\right\}=f\partial_v\phi^{(0)*}.
    \label{eq:PBphiQ}
\end{equation}

\section{NU gauge and radiative fall-offs}
\label{sec:NHrad}

In this section, we compare the radiative fall-offs of gravitational perturbations near horizons with those at null infinity. In the gauge-invariant formulation of gravitational perturbations \cite{Kodama:2003jz}, each independent harmonic with $\ell\geq2$ is described by a master field of scalar, vector or tensor type, denoted by $\Phi_S$, $\Phi_V$ and $\Phi_T$, respectively. In Appendix~\ref{app:KI}, we review this formulation and the metric reconstruction in Regge--Wheeler (RW) gauge. Here we reconstruct the metric perturbations in NU gauge.

The master fields defined in \eqref{eq:PhiVT} and \eqref{eq:PhiS} satisfy the equations
\begin{equation}
    2H\partial_v\partial_r\Phi_I+\partial_r(F\partial_r\Phi_I)-\mathcal V_I(r)\Phi_I=0,\qquad I=S,V,T,
    \label{eq:ME}
\end{equation}
where the potentials $\mathcal V_I$ are given in \eqref{eq:VS}--\eqref{eq:VT}. Using the scalar, vector and tensor harmonics on $S^{D-2}$ with the corresponding eigenvalues $k_S^2$, $k_V^2$ and $k_T^2$ given in \eqref{eq:k2}, we decompose the metric fields in \eqref{eq:hdec} as
\begin{align}
    C&=\sum_{\ell\geq0,m}C_{\ell m}Y_{\ell m},\qquad T=\sum_{\ell\geq0,m}T_{\ell m}Y_{\ell m},\notag\\
    U_A&=\sum_{\ell\geq1,m}U_{S,\ell m}D_AY_{\ell m}+\sum_{\ell\geq1,p}U_{V,\ell p}V_A^{\ell p},\notag\\
    N_{AB}&=\sum_{\ell\geq2,m}N_{S,\ell m}\left(D_AD_BY_{\ell m}+\frac{k_S^2}{D-2}q_{AB}Y_{\ell m}\right)\notag\\
    &\quad+2\sum_{\ell\geq2,p}N_{V,\ell p}D_{(A}V_{B)}^{\ell p}+\sum_{\ell\geq2,j}N_{T,\ell j}\mathbb T_{AB}^{\ell j}.
    \label{eq:harmonics}
\end{align}
In the following, we consider the radiative modes with $\ell\geq2$ and suppress the harmonic labels $\ell,m,p,j$ unless otherwise specified. The scalar coefficients of $C$ and $T$ are denoted by $C_S$ and $T_S$, respectively. With $m_S=k_S^2-(D-2)$ and $m_V=k_V^2-(D-3)$, the scalar, vector and tensor contributions to $N_{AB}$ satisfy
\begin{align}
    D^BN_{AB}^S&=-\frac{D-3}{D-2}m_SN_SD_AY,\qquad D^AD^BN_{AB}^S=\frac{D-3}{D-2}k_S^2m_SN_SY,\notag\\
    D^BN_{AB}^V&=-m_VN_VV_A,\qquad D^AD^BN_{AB}^V=0,\notag\\
    D^BN_{AB}^T&=0.
    \label{eq:divN}
\end{align}

Starting from the metric perturbations reconstructed in RW gauge in Appendix~\ref{app:KI}, we perform a gauge transformation
\begin{equation}
    h_{\mu\nu}=h_{\mu\nu}^{\rm RW}+\mathcal L_\xi\bar g_{\mu\nu},\qquad h_{rr}=h_{rv}=h_{rA}=0,
\end{equation}
where the gauge vector is decomposed as
\begin{equation}
    \xi^a=\xi_S^aY,\qquad \xi^A=\xi_SD^AY+\xi_VV^A,\qquad a=v,r.
    \label{eq:xiHarm}
\end{equation}
We first choose a particular solution with $\xi^\mu|_{r=r_{\rm H}}=0$. The general solution is obtained by adding the residual gauge transformations \eqref{eq:residual}.

\paragraph{Scalar sector.}
The gauge-invariant fields $G_{ab}$ and $P_S$ defined in \eqref{eq:KIinv} are expressed in terms of $\Phi_S$ in \eqref{eq:PhiS}. Inserting the metric perturbation \eqref{eq:RWS} and the scalar part of \eqref{eq:xiHarm} into the NU gauge conditions, we obtain
\begin{align}
    \partial_r\xi_S^v&=-\frac{H}{2}G_{rr},\notag\\
    \partial_r\xi_S^r&=-HG_{vr}+HF\partial_r\xi_S^v-\partial_v\xi_S^v,\notag\\
    \partial_r\xi_S&=-\frac{H}{r^2}\xi_S^v.
    \label{eq:xiSode}
\end{align}
Integrating \eqref{eq:xiSode}, we obtain
\begin{align}
    \xi_S^v(v,r)&=-\frac{H}{2}\int_{r_{\rm H}}^r\dd s\,G_{rr}(v,s),\notag\\
    \xi_S^r(v,r)&=\int_{r_{\rm H}}^r\dd s\left[-HG_{vr}(v,s)+HF(s)\partial_s\xi_S^v(v,s)-\partial_v\xi_S^v(v,s)\right],\notag\\
    \xi_S(v,r)&=-H\int_{r_{\rm H}}^r\dd s\,\frac{\xi_S^v(v,s)}{s^2}.
\end{align}
The metric fields in NU gauge are then given by
\begin{align}
    C_S&=G_{vv}-(\partial_rF)\xi_S^r-2F\partial_v\xi_S^v+2H\partial_v\xi_S^r,\notag\\
    U_S&=r^2\partial_v\xi_S-F\xi_S^v+H\xi_S^r,\notag\\
    N_S&=2r^2\xi_S,\notag\\
    T_S&=2(D-2)r^2P_S+2(D-2)r\xi_S^r-2k_S^2r^2\xi_S.
    \label{eq:NUscalar}
\end{align}

\paragraph{Vector sector.}
With $\Psi_V=r^{(D-2)/2}\Phi_V$ defined in \eqref{eq:PhiVT}, the NU gauge condition $h_{rA}=0$ for the metric perturbation \eqref{eq:RWV} gives
\begin{equation}
    \partial_r\xi_V=\frac{H}{m_Vr^{D-2}}\partial_r\Psi_V.
\end{equation}
Integrating this equation gives
\begin{equation}
    \xi_V(v,r)=\frac{H}{m_V}\int_{r_{\rm H}}^r\dd s\,\frac{\partial_s\Psi_V(v,s)}{s^{D-2}}.
\end{equation}
The corresponding metric fields are
\begin{equation}
    N_V=r^2\xi_V,\qquad U_V=\partial_vN_V+\frac{F\partial_r\Psi_V+H\partial_v\Psi_V}{m_Vr^{D-4}}.
    \label{eq:NUvector}
\end{equation}

\paragraph{Tensor sector.}
The tensor-type perturbation \eqref{eq:RWT} already satisfies the NU gauge conditions, and thus
\begin{equation}
    N_T=r^{(6-D)/2}\Phi_T.
\end{equation}

To study the radiative fall-offs, we express the angular metric fields directly in terms of the master fields. Using the reconstruction relations above and $L(r)$ defined in \eqref{eq:KIL}, we obtain
\begin{align}
    \frac{N_S(v,r)}{r^2}&=\int_{r_{\rm H}}^r\dd s\left(\frac{1}{s}-\frac{1}{r}\right)\frac{s^{4-D}}{L(s)}\partial_s^2\left[s^{(D-2)/2}L(s)\Phi_S(v,s)\right],\notag\\
    \frac{N_V(v,r)}{r^2}&=\frac{H}{m_V}\int_{r_{\rm H}}^r\frac{\dd s}{s^{D-2}}\partial_s\left[s^{(D-2)/2}\Phi_V(v,s)\right],\notag\\
    \frac{N_T(v,r)}{r^2}&=r^{-(D-2)/2}\Phi_T(v,r).
    \label{eq:Nrecon}
\end{align}
The residual contributions to $N_{AB}$ can be restored using \eqref{eq:deltaN}.

Near a nonextremal horizon, the coefficients of the master equations \eqref{eq:ME} are regular at $r=r_{\rm H}>0$. For master fields admitting regular near-horizon expansions,
\begin{equation}
    \Phi_I(v,r)=\Phi_I^{(0)}(v)+\rho\Phi_I^{(1)}(v)+\mathcal O(\rho^2),
\end{equation}
the leading order of \eqref{eq:ME} gives
\begin{equation}
    (\partial_v+\kappa)\Phi_I^{(1)}=\frac{H}{2}\mathcal V_I(r_{\rm H})\Phi_I^{(0)}.
    \label{eq:ME0}
\end{equation}
Thus, $\Phi_I^{(0)}$ is free characteristic data, and the master equations determine the evolution of the higher-order coefficients. The reconstructed metric fields in NU gauge satisfy the vacuum equations in Section~\ref{sec:hierarchy} whenever the master equations \eqref{eq:ME} are satisfied.

Since all radial factors in \eqref{eq:Nrecon} admit regular expansions at $r_{\rm H}>0$, the reconstructed metric fields admit expansions in integer powers of $\rho$,
\begin{equation}
    N_I(v,r)=N_I^{(0)}(v)+\rho N_I^{(1)}(v)+\mathcal O(\rho^2).
\end{equation}
The same holds for the remaining metric fields. 

We now consider future null infinity in the asymptotically flat case with $\Lambda=0$. We introduce $z=1/r$. The master equations become
\begin{equation}
    2\partial_u\partial_z\Phi_I+\partial_z(Fz^2\partial_z\Phi_I)-\frac{\mathcal V_I}{z^2}\Phi_I=0,
    \label{eq:MEinf}
\end{equation}
whose coefficients are regular at $z=0$, since $\mathcal V_I=\mathcal O(z^2)$. For a radiative branch admitting an integer-power expansion
\begin{equation}
    \Phi_I(u,r)=\Phi_I^\infty(u)+z\Phi_I^{(1),\infty}(u)+\mathcal O(z^2),
\end{equation}
the leading order of \eqref{eq:MEinf} gives
\begin{equation}
    2\partial_u\Phi_I^{(1),\infty}=\left[\ell(\ell+D-3)+\frac{(D-2)(D-4)}{4}\right]\Phi_I^\infty.
\end{equation}
As in the near-horizon case, the leading master data $\Phi_I^\infty$ are arbitrary.

However, the regularity of the master fields at $z=0$ does not imply an integer-power expansion of the metric fields. For $D>4$, the radial factor in the scalar reconstruction in \eqref{eq:Nrecon} behaves as
\begin{equation}
    \frac{r^{4-D}}{L(r)}\partial_r^2\left[r^{(D-2)/2}L(r)\Phi_S\right]\sim\frac{(D-2)(D-4)}{4}r^{-(D-2)/2}\Phi_S^\infty.
\end{equation}
Removing the homogeneous contributions in the radial integrals by residual gauge transformations, we obtain for $D>4$
\begin{equation}
    \frac{N_S}{r^2}\sim r^{-(D-2)/2}\Phi_S^\infty,\qquad \frac{N_V}{r^2}\sim\frac{1}{m_V}r^{-(D-2)/2}\Phi_V^\infty,\qquad \frac{N_T}{r^2}\sim r^{-(D-2)/2}\Phi_T^\infty.
    \label{eq:Ninf}
\end{equation}
For $D=4$, the scalar reconstruction requires a separate asymptotic gauge fixing, which yields the same radiative fall-off.

At null infinity, the radiative data enter $N_{AB}/r^2$ at order $z^{(D-2)/2}$. An integer-power expansion in $z$ would therefore exclude gravitational radiation in odd spacetime dimensions. Near horizons, by contrast, gravitational radiation is compatible with an integer-power expansion in $\rho$ for any $D>3$.
\section{Soft graviton theorem near horizons}
\label{sec:soft}
In this section, we derive the mode expansion of the gravitational news $\mathcal N_{AB}$ and the leading soft graviton theorem near SdS horizons. Unlike in Minkowski spacetime, there is no natural spatial momentum basis on the SdS background due to the absence of spatial translation symmetry~\cite{Wald:1995yp}. We instead use Killing frequency and spherical harmonics, as in our previous work on the near-horizon soft photon theorem \cite{Zhang:2026nea}. We compare the resulting soft theorem with the flat-space theorem in the same mode basis and with the same normalization, as given in Appendix~\ref{app:flatsoft}.
\subsection{Mode expansion}
\label{sec:modeexp}

For each harmonic in \eqref{eq:harmonics} with $\ell\geq2$, we write a positive Killing-frequency master mode as
\begin{equation}
    \Phi_I(v,r)=e^{-i\omega v}\mathcal R^I_{\omega\ell}(r),\qquad \omega>0,
\end{equation}
where $I=S,V,T$ and the degeneracy labels are suppressed. Substituting this expression into \eqref{eq:ME}, we obtain
\begin{equation}
    F\partial_r^2\mathcal R^I_{\omega\ell}+(\partial_r F-2iH\omega)\partial_r\mathcal R^I_{\omega\ell}-\mathcal V_I\mathcal R^I_{\omega\ell}=0.
    \label{eq:Rode}
\end{equation}
We choose the regular solution near the horizon and normalize it by $\mathcal R^I_{\omega\ell}(r_{\rm H})=1$. From \eqref{eq:ME0}, we have
\begin{equation}
    \mathcal R^I_{\omega\ell}(r)=1+\frac{\mathcal V_I(r_{\rm H})}{2H(\kappa-i\omega)}\rho+\mathcal O(\rho^2).
\end{equation}
The nonzero-frequency part of the master fields can therefore be expanded as
\begin{equation}
    \Phi_{I,\ell\sigma}(v,r)=\int_0^\infty\dd\omega\,\mathcal A^I_{\omega\ell\sigma}e^{-i\omega v}\mathcal R^I_{\omega\ell}(r)+\mathrm{c.c.},
    \label{eq:PhiModes}
\end{equation}
where we use real harmonics and $\sigma=m,p,j$ for the scalar, vector and tensor sectors, respectively.

In the reconstruction in Section~\ref{sec:NHrad}, we have not imposed the additional fall-off conditions \eqref{eq:T0} and \eqref{eq:bcU}. We impose these conditions using the residual gauge freedom and show that they do not restrict the radiative master modes.

In the scalar sector, imposing $T_S^{(0)}=T_S^{(1)}=0$ on \eqref{eq:NUscalar} and using \eqref{eq:xiSode}, we obtain at $r=r_{\rm H}$
\begin{align}
    \xi_S^r&=r_{\rm H}\left(\frac{k_S^2}{D-2}\xi_S-P_S\right),\notag\\
    \left(Hk_S^2-(D-2)r_{\rm H}\partial_v\right)\xi_S^v&=(D-2)\left(\xi_S^r+Hr_{\rm H}G_{vr}-r_{\rm H}^2\partial_rP_S\right).
\end{align}
Substituting these relations into \eqref{eq:bcU} and using \eqref{eq:PhiS} and \eqref{eq:Rode}, we obtain for a mode of frequency $\omega$
\begin{equation}
    N_S^{(0)}=r_{\rm H}^{(6-D)/2}\frac{iH\omega-\gamma_\ell}{iH\omega+\gamma_\ell}\Phi_S^{(0)},
\end{equation}
where
\begin{equation}
    \gamma_\ell=\frac{2(D-3)k_S^2m_S}{(D-2)^2r_{\rm H}\left(2k_S^2-2H\kappa r_{\rm H}-\frac{4\Lambda r_{\rm H}^2}{D-2}\right)}.
\end{equation}
On the SdS background, $\gamma_\ell>0$ for $\ell\geq2$. Hence the fall-off conditions can be imposed for arbitrary nonzero-frequency scalar master data.

In the vector sector, \eqref{eq:bcU} gives $U_V^{(0)}=0$. Evaluating \eqref{eq:NUvector} at the horizon, we obtain
\begin{equation}
    \partial_vN_V^{(0)}=-\frac{H}{m_Vr_{\rm H}^{D-4}}\partial_v\Psi_V^{(0)}.
\end{equation}
The tensor sector already satisfies both fall-off conditions. Thus, for nonzero-frequency modes, the horizon data in the three sectors are given by
\begin{align}
    N_S^{(0)}&=r_{\rm H}^{(6-D)/2}\frac{iH\omega-\gamma_\ell}{iH\omega+\gamma_\ell}\Phi_S^{(0)},\notag\\
    N_V^{(0)}&=-\frac{H}{m_V}r_{\rm H}^{(6-D)/2}\Phi_V^{(0)},\qquad N_T^{(0)}=r_{\rm H}^{(6-D)/2}\Phi_T^{(0)}.
    \label{eq:N0Phi}
\end{align}

We choose the scalar, vector and tensor harmonics in \eqref{eq:k2} to have unit norm on $S^{D-2}$. Using \eqref{eq:divN}, we construct an orthonormal basis of symmetric traceless tensor harmonics as
\begin{align}
    \mathcal Y_{AB}^{S,\ell m}&=\frac{1}{\sqrt{b_\ell}}\left(D_AD_BY_{\ell m}+\frac{k_S^2}{D-2}q_{AB}Y_{\ell m}\right),\notag\\
    \mathcal Y_{AB}^{V,\ell p}&=\sqrt{\frac{2}{m_V}}D_{(A}V_{B)}^{\ell p},\qquad \mathcal Y_{AB}^{T,\ell j}=\mathbb T_{AB}^{\ell j},
    \label{eq:Ynorm}
\end{align}
where $b_\ell=\frac{D-3}{D-2}k_S^2m_S$. These harmonics satisfy
\begin{equation}
    \int\dd\Omega_{D-2}\,\mathcal Y_{AB}^{I,\ell\sigma}\mathcal Y^{AB,J,\ell'\sigma'}=\delta^{IJ}\delta_{\ell\ell'}\delta_{\sigma\sigma'}.
    \label{eq:Yorth}
\end{equation}
Using \eqref{eq:PhiModes} and \eqref{eq:N0Phi}, the radiative part of the horizon metric can be written as
\begin{equation}
    N_{AB}^{(0)}(v,x)=r_{\rm H}^{(6-D)/2}\int_0^\infty\dd\omega\sum_{I,\ell\geq2,\sigma}a^I_{\omega\ell\sigma}\mathcal Y_{AB}^{I,\ell\sigma}(x)e^{-i\omega v}+\mathrm{c.c.},
    \label{eq:Nmodes}
\end{equation}
where the mode amplitudes are related to those of the master fields by
\begin{equation}
    a^S=\sqrt{b_\ell}\frac{iH\omega-\gamma_\ell}{iH\omega+\gamma_\ell}\mathcal A^S,\qquad a^V=-H\sqrt{\frac{2}{m_V}}\mathcal A^V,\qquad a^T=\mathcal A^T.
    \label{eq:aA}
\end{equation}
Here the frequency and harmonic labels are suppressed. The gravitational news then takes the form
\begin{equation}
    \mathcal N_{AB}(v,x)=-ir_{\rm H}^{(6-D)/2}\int_0^\infty\dd\omega\,\omega\sum_{I,\ell\geq2,\sigma}a^I_{\omega\ell\sigma}\mathcal Y_{AB}^{I,\ell\sigma}(x)e^{-i\omega v}+\mathrm{c.c.}
    \label{eq:newsModes}
\end{equation}

Substituting \eqref{eq:Nmodes} and \eqref{eq:newsModes} into the horizon symplectic form \eqref{eq:OmegaRad} and using \eqref{eq:Yorth}, we obtain
\begin{equation}
    \Omega_{\mathcal H^+}^{\mathrm{rad}}=i\pi\int_0^\infty\dd\omega\,\omega\sum_{I,\ell\geq2,\sigma}\delta a^{I*}_{\omega\ell\sigma}\wedge\delta a^I_{\omega\ell\sigma}.
\end{equation}
Canonical quantization promotes the mode amplitudes to operators satisfying
\begin{equation}
    [\widehat a^I_{\omega\ell\sigma},\widehat a^{J\dagger}_{\omega'\ell'\sigma'}]=\frac{1}{\pi\omega}\delta^{IJ}\delta(\omega-\omega')\delta_{\ell\ell'}\delta_{\sigma\sigma'}.
    \label{eq:aComm}
\end{equation}
By completeness of the tensor harmonics, \eqref{eq:aComm} reproduces the canonical relation \eqref{eq:PBgrav}.

The vacuum for positive Killing frequency on $\mathcal H^+$ and the normalized one-graviton states are defined by
\begin{equation}
    \widehat a^I_{\omega\ell\sigma}\ket{0}_{\mathcal H^+}=0,\qquad \ket{\omega\ell\sigma;I}_{\mathcal H^+}=\sqrt{\pi\omega}\,\widehat a^{I\dagger}_{\omega\ell\sigma}\ket{0}_{\mathcal H^+}.
\end{equation}

\subsection{Ward identity and soft theorem}
\label{sec:ward}

We expand the supertranslation parameter in scalar harmonics as
\begin{equation}
    f(x)=\sum_{\ell\geq0,m}f_{\ell m}Y_{\ell m}(x),\qquad f_{\ell m}=\int\dd\Omega_{D-2}\,fY_{\ell m}.
\end{equation}
For the normalized tensor harmonics defined in \eqref{eq:Ynorm}, the divergence relations \eqref{eq:divN} give
\begin{equation}
    D^AD^B\mathcal Y_{AB}^{S,\ell m}=\sqrt{b_\ell}Y_{\ell m},\qquad D^AD^B\mathcal Y_{AB}^{V,\ell p}=D^AD^B\mathcal Y_{AB}^{T,\ell j}=0.
\end{equation}
Thus, only the scalar-type gravitons contribute to the soft charge. Substituting the news expansion \eqref{eq:newsModes} into \eqref{eq:QS} and integrating over a symmetric finite interval in $v$ before taking its length to infinity, we obtain
\begin{equation}
    \widehat Q_f^{\mathrm S,\mathrm{out}}=-\frac{i\pi H}{2}r_{\rm H}^{(D-4)/2}\sum_{\ell\geq2,m}f_{\ell m}\sqrt{b_\ell}\lim_{\omega\to0^+}\omega\left(\widehat a^{S,\mathrm{out}}_{\omega\ell m}-\widehat a^{S,\mathrm{out}\dagger}_{\omega\ell m}\right).
    \label{eq:QSout}
\end{equation}
The zero-frequency limit corresponds to the memory $\Delta N_{AB}$ defined in \eqref{eq:Nend}.

The analysis on $\mathcal H^-$ follows by replacing $v$ with $u$ and $H$ with $-H$, according to \eqref{eq:past}. We use the same tensor harmonics and mode normalization on both horizons and denote the incoming and outgoing mode operators by $\widehat a^{I,\mathrm{in}}_{\omega\ell\sigma}$ and $\widehat a^{I,\mathrm{out}}_{\omega\ell\sigma}$, respectively. With the endpoint condition $Q_f|_{u\to-\infty}=0$ on $\mathcal H^-$, the incoming soft charge is
\begin{equation}
    \widehat Q_f^{\mathrm S,\mathrm{in}}=\frac{i\pi H}{2}r_{\rm H}^{(D-4)/2}\sum_{\ell\geq2,m}f_{\ell m}\sqrt{b_\ell}\lim_{\omega\to0^+}\omega\left(\widehat a^{S,\mathrm{in}}_{\omega\ell m}-\widehat a^{S,\mathrm{in}\dagger}_{\omega\ell m}\right).
    \label{eq:QSin}
\end{equation}

We label the incoming and outgoing hard particles by their Killing energies and angular positions, $(E_k^{\mathrm{in}},x_k^{\mathrm{in}})$ and $(E_j^{\mathrm{out}},x_j^{\mathrm{out}})$, respectively. Quantizing \eqref{eq:PBphiQ} and taking the vacuum hard charge to vanish, we obtain
\begin{align}
    \widehat Q_f^{\mathrm H,\mathrm{in}}\ket{\mathrm{in}}&=\left[\sum_k E_k^{\mathrm{in}}f(x_k^{\mathrm{in}})\right]\ket{\mathrm{in}},\notag\\
    \bra{\mathrm{out}}\widehat Q_f^{\mathrm H,\mathrm{out}}&=\left[\sum_j E_j^{\mathrm{out}}f(x_j^{\mathrm{out}})\right]\bra{\mathrm{out}}.
    \label{eq:QHstates}
\end{align}

Following previous studies of near-horizon soft theorems \cite{Cheng:2022xyr,Cheng:2022xgm}, we consider scattering from $\mathcal H^-$ to $\mathcal H^+$ with no charge flux through the other horizon. We assume that the supertranslation symmetry with parameter $f(x)$ is preserved by the scattering operator $\mathcal S$. We further assume that the charges match at the bifurcation sphere~\cite{Strominger:2017zoo}. The corresponding Ward identity reads 
\begin{equation}
    \bra{\mathrm{out}}\left(\widehat Q_f^{\mathrm{out}}\mathcal S-\mathcal S\widehat Q_f^{\mathrm{in}}\right)\ket{\mathrm{in}}=0,\qquad \widehat Q_f=\widehat Q_f^{\mathrm S}+\widehat Q_f^{\mathrm H}.
\end{equation}
Using \eqref{eq:QHstates}, we obtain
\begin{align}
    &\bra{\mathrm{out}}\left(\widehat Q_f^{\mathrm S,\mathrm{out}}\mathcal S-\mathcal S\widehat Q_f^{\mathrm S,\mathrm{in}}\right)\ket{\mathrm{in}}=-\left[\sum_j E_j^{\mathrm{out}}f(x_j^{\mathrm{out}})-\sum_k E_k^{\mathrm{in}}f(x_k^{\mathrm{in}})\right]\mathcal M,
    \label{eq:WardS}
\end{align}
where $\mathcal M=\bra{\mathrm{out}}\mathcal S\ket{\mathrm{in}}$.

Substituting \eqref{eq:QSout} and \eqref{eq:QSin} into \eqref{eq:WardS} and choosing $f(x)=Y_{\ell m}(x)$, we obtain the soft graviton theorem in the spherical-mode basis
\begin{align}
    &\lim_{\omega\to0^+}\omega\bra{\mathrm{out}}\left(\widehat a^{S,\mathrm{out}}_{\omega\ell m}\mathcal S-\mathcal S\widehat a^{S,\mathrm{in}\dagger}_{\omega\ell m}\right)\ket{\mathrm{in}}\notag\\
    &\quad=-\frac{2iH}{\pi r_{\rm H}^{(D-4)/2}\sqrt{b_\ell}}\left[\sum_j E_j^{\mathrm{out}}Y_{\ell m}(x_j^{\mathrm{out}})-\sum_k E_k^{\mathrm{in}}Y_{\ell m}(x_k^{\mathrm{in}})\right]\mathcal M,\qquad \ell\geq2.
    \label{eq:softLM}
\end{align}

For the monopole and dipole supertranslations, the soft charge vanishes. Assuming no additional boundary charges for these modes, the Ward identity \eqref{eq:WardS} reduces to
\begin{align}
    \sum_j E_j^{\mathrm{out}}&=\sum_k E_k^{\mathrm{in}},\notag\\
    \sum_j E_j^{\mathrm{out}}Y_{1m}(x_j^{\mathrm{out}})&=\sum_k E_k^{\mathrm{in}}Y_{1m}(x_k^{\mathrm{in}}).
    \label{eq:Ward01}
\end{align}
The first relation expresses the conservation of total Killing energy, while the second expresses the conservation of the dipole moments of the energy flux.

The position-space form of the soft theorem follows from the completeness relation
\begin{equation}
    \sum_{\ell\geq2,m}Y_{\ell m}(x)Y_{\ell m}(y)=\delta_{D-2}(x,y)-\frac{1+(D-1)\hat x\cdot\hat y}{\operatorname{vol}(S^{D-2})},
\end{equation}
where $\hat x$ and $\hat y$ are the unit embedding vectors of $S^{D-2}$. Multiplying \eqref{eq:softLM} by $\sqrt{b_\ell}Y_{\ell m}(x)$, summing over $\ell,m$ and using \eqref{eq:Ward01}, we obtain
\begin{align}
    &\lim_{\omega\to0^+}\omega\sum_{\ell\geq2,m}\sqrt{b_\ell}Y_{\ell m}(x)\bra{\mathrm{out}}\left(\widehat a^{S,\mathrm{out}}_{\omega\ell m}\mathcal S-\mathcal S\widehat a^{S,\mathrm{in}\dagger}_{\omega\ell m}\right)\ket{\mathrm{in}}\notag\\
    &\quad=-\frac{2iH}{\pi r_{\rm H}^{(D-4)/2}}\left[\sum_j E_j^{\mathrm{out}}\delta_{D-2}(x,x_j^{\mathrm{out}})-\sum_k E_k^{\mathrm{in}}\delta_{D-2}(x,x_k^{\mathrm{in}})\right]\mathcal M.
    \label{eq:softX}
\end{align}

Comparing \eqref{eq:softLM} with the flat-space soft theorem \eqref{eq:softM} derived in Appendix~\ref{app:flatsoft}, we find that both theorems involve only scalar-type gravitons and have the same frequency and angular dependence in four dimensions, up to an overall phase in the soft factor. In higher dimensions, the frequency dependence in the soft limits are $\omega$ near horizons and $\omega^{(6-D)/2}$ at null infinity, while the angular factors are proportional to $1/\sqrt{b_\ell}$ and $\sqrt{b_\ell}\Gamma(\ell-1)/\Gamma(\ell+D-1)$, respectively. The dimension-dependent frequency dependence at null infinity arises from the conversion between plane-wave modes and spherical radiative modes, as shown in Appendix~\ref{app:flatsoft}. At large $\ell$, the angular factors behave as $\ell^{-2}$ near horizons and $\ell^{-(D-2)}$ at null infinity.

\section{Conclusion}
\label{sec:conclusion}
In this work, we first derived the general near-horizon solution space of linearized gravity in SdS spacetime with regular fall-off conditions in generic dimensions. By imposing further fall-off conditions, we reduced the solution space such that the supertranslation charge admits a decomposition into soft and hard parts. The soft charge depends linearly on the gravitational news, while the hard charge, after a suitable modification of the matter stress tensor, depends only on the energy flux through the horizon. We also constructed the corresponding near-horizon phase space.

Using the gauge-invariant master equations for gravitational perturbations, we studied the radiative fall-offs near horizons and at null infinity. We showed that the radiative data near horizons are compatible with regular expansions in integer powers of $\rho$ in any spacetime dimension $D>3$. At null infinity, however, the radiative fall-offs depend on the spacetime dimension and involve half-integer powers of $1/r$ in odd dimensions.

We further derived the mode expansion of the free radiative data $N_{AB}^{(0)}$ on the horizon in Killing frequency and spherical harmonics. Through canonical quantization of the horizon phase space, we obtained the soft charge in terms of the graviton mode operators and derived the leading soft graviton theorem near both the black hole and cosmological horizons of SdS spacetime from the supertranslation Ward identity. Comparing our results with the flat-space soft graviton theorem in the same mode basis and with the same normalization, we found that the near-horizon soft theorem has the same soft-frequency scaling in all dimensions, whereas its flat-space counterpart exhibits a dimension-dependent scaling. The angular dependence of the two soft factors also differs for $D>4$.

It would also be interesting to investigate the subleading soft graviton theorem near horizons and to extend the analysis to backgrounds without spherical symmetry.

\section*{Acknowledgments}

The author thanks Pujian Mao for useful discussions and acknowledges financial support from the China Scholarship Council (CSC).

\appendix
\section{Modification of the stress tensor}
\label{app:stress}

Following \cite{Mao:2023dsy}, we modify the stress tensor by a conserved symmetric tensor $\Upsilon_{\mu\nu}$ as
\begin{equation}
    T_{\mu\nu}^{\mathrm m}=\widetilde T_{\mu\nu}^{\mathrm m}-\Upsilon_{\mu\nu},\qquad \bar\nabla^\mu\Upsilon_{\mu\nu}=0,
\end{equation}
where $\widetilde T_{\mu\nu}^{\mathrm m}$ is the original conserved stress tensor in the same normalization. The condition $T_{\rho\mu}^{\mathrm m}=0$ requires $\Upsilon_{\rho\mu}=\widetilde T_{\rho\mu}^{\mathrm m}$.

The radial component of the conservation equations for $\Upsilon_{\mu\nu}$ gives
\begin{align}
    q^{AB}\Upsilon_{AB}={}&r^3\left[H\partial_v\widetilde T_{\rho\rho}^{\mathrm m}+\frac{1}{r^{D-2}}\partial_\rho\left[r^{D-2}\left(H\widetilde T_{v\rho}^{\mathrm m}+F\widetilde T_{\rho\rho}^{\mathrm m}\right)\right]\right.\left.+\frac{1}{r^2}D^A\widetilde T_{\rho A}^{\mathrm m}+\frac{\partial_\rho F}{2}\widetilde T_{\rho\rho}^{\mathrm m}\right].
\end{align}
Since $\widetilde T_{\mu\nu}^{\mathrm m}$ is conserved, this reduces to $q^{AB}\Upsilon_{AB}=q^{AB}\widetilde T_{AB}^{\mathrm m}$. The traceless part of $\Upsilon_{AB}$ remains arbitrary.

The angular and temporal components of the conservation equations give
\begin{align}
    \partial_\rho(r^{D-2}\Upsilon_{vA})={}&-H\partial_\rho(r^{D-2}F\widetilde T_{\rho A}^{\mathrm m})-r^{D-2}\partial_v\widetilde T_{\rho A}^{\mathrm m}-Hr^{D-4}D^B\Upsilon_{BA},\\
    \partial_\rho(r^{D-2}\Upsilon_{vv})={}&-H\partial_\rho(r^{D-2}F\widetilde T_{\rho v}^{\mathrm m})-r^{D-2}\partial_v\widetilde T_{\rho v}^{\mathrm m}-Hr^{D-4}D^A\Upsilon_{vA}.
\end{align}
Using the conservation of $\widetilde T_{\mu\nu}^{\mathrm m}$, we obtain the radial solutions
\begin{align}
    \Upsilon_{vA}={}&\widetilde T_{vA}^{\mathrm m}-\left(\frac{r_{\rm H}}{r}\right)^{D-2}\left(\widetilde T_{vA}^{\mathrm m(0)}-\Upsilon_{vA}^{(0)}\right)+\frac{H}{r^{D-2}}\int_0^\rho\dd\rho'\,r^{D-4}D^B\left(\widetilde T_{BA}^{\mathrm m}-\Upsilon_{BA}\right),\\
    \Upsilon_{vv}={}&\widetilde T_{vv}^{\mathrm m}-\left(\frac{r_{\rm H}}{r}\right)^{D-2}\left(\widetilde T_{vv}^{\mathrm m(0)}-\Upsilon_{vv}^{(0)}\right)+\frac{H}{r^{D-2}}\int_0^\rho\dd\rho'\,r^{D-4}D^A\left(\widetilde T_{vA}^{\mathrm m}-\Upsilon_{vA}\right).
\end{align}
All quantities in the integrands are evaluated at $\rho'$. The leading coefficients $\Upsilon_{vA}^{(0)}$ and $\Upsilon_{vv}^{(0)}$ are arbitrary functions of $(v,x)$. The corresponding components of the modified stress tensor at the horizon are
\begin{equation}
    T_{vv}^{\mathrm m(0)}=\widetilde T_{vv}^{\mathrm m(0)}-\Upsilon_{vv}^{(0)},\qquad T_{vA}^{\mathrm m(0)}=\widetilde T_{vA}^{\mathrm m(0)}-\Upsilon_{vA}^{(0)}.
\end{equation}
We choose
\begin{equation}
    \Upsilon_{vv}^{(0)}=0,\qquad \Upsilon_{vA}^{(0)}=\widetilde T_{vA}^{\mathrm m(0)},
    \label{eq:Ups0}
\end{equation}
such that $T_{vA}^{\mathrm m(0)}=0$ while the energy flux through the horizon remains unchanged.

\section{Gauge-invariant black hole perturbations and metric reconstruction}
\label{app:KI}

In this appendix, we review the gauge-invariant theory of gravitational perturbations on spherically symmetric spacetimes~\cite{Kodama:2003jz}. Here $a,b=v,r$ and $A,B=1,\ldots,D-2$ refer to the two-dimensional orbit space and the sphere, respectively. We write the background metric \eqref{eq:bg} as $g_{ab}\dd x^a\dd x^b+r^2q_{AB}\dd x^A\dd x^B$, where $g_{ab}\dd x^a\dd x^b=-F\dd v^2+2H\dd v\dd r$ and $\nabla_a$ denotes the covariant derivative compatible with $g_{ab}$.

In $D>3$ dimensions, the scalar, transverse vector and transverse traceless tensor harmonics on $S^{D-2}$ satisfy
\begin{align}
    -D^2Y_{\ell m}&=k_S^2Y_{\ell m},&k_S^2&=\ell(\ell+D-3),\notag\\
    -D^2V_A^{\ell p}&=k_V^2V_A^{\ell p},&k_V^2&=\ell(\ell+D-3)-1,\notag\\
    -D^2\mathbb T_{AB}^{\ell j}&=k_T^2\mathbb T_{AB}^{\ell j},&k_T^2&=\ell(\ell+D-3)-2,
    \label{eq:k2}
\end{align}
where $D^AV_A^{\ell p}=0$, $D^A\mathbb T_{AB}^{\ell j}=0$ and $q^{AB}\mathbb T_{AB}^{\ell j}=0$. Transverse traceless tensor harmonics are absent for $D=4$. We restrict to $\ell\geq2$ and suppress the harmonic labels. The derived harmonics are
\begin{equation}
    Y_A=-\frac{1}{k_S}D_AY,\qquad Y_{AB}=\frac{1}{k_S^2}D_AD_BY+\frac{1}{D-2}q_{AB}Y,\qquad V_{AB}=-\frac{1}{k_V}D_{(A}V_{B)}.
\end{equation}
For each harmonic, the metric perturbation is decomposed as
\begin{equation}
    h_{\mu\nu}=\begin{pmatrix}
        f_{ab}^S Y & r(f_a^S Y_B+f_a^V V_B)\\
        r(f_b^S Y_A+f_b^V V_A)&2r^2(H_Lq_{AB}Y+H_T^SY_{AB}+H_T^VV_{AB}+H_T^T\mathbb T_{AB})
    \end{pmatrix}.
\end{equation}
The coefficients depend only on $v$ and $r$, and the three sectors decouple in the linearized vacuum Einstein equations. We define
\begin{align}
    X_a&=\frac{r}{k_S}\left(f_a^S+\frac{r}{k_S}\nabla_a H_T^S\right),\notag\\
    P_S&=H_L+\frac{H_T^S}{D-2}+\frac{\nabla^a r}{r}X_a,\qquad G_{ab}=f_{ab}^S+2\nabla_{(a}X_{b)},\notag\\
    P_a^V&=f_a^V+\frac{r}{k_V}\nabla_a H_T^V.
    \label{eq:KIinv}
\end{align}
The combinations $P_S$, $G_{ab}$ and $P_a^V$ are gauge invariant, as is $H_T^T$. We define $m_S=k_S^2-(D-2)$, $m_V=k_V^2-(D-3)$ and
\begin{equation}
    L=k_S^2+(D-2)\left(\frac{r}{2}\partial_r F-F\right),\qquad \alpha_S=\frac{D-2}{2r}-\frac{\partial_r L}{L}.
    \label{eq:KIL}
\end{equation}
The vector and tensor master fields are defined by
\begin{equation}
    \Psi_V=r^{(D-2)/2}\Phi_V,\qquad r^{D-3}P_a^V=-\frac{1}{m_V}g_{ab}\epsilon^{bc}\nabla_c\Psi_V,\qquad \Phi_T=2r^{(D-2)/2}H_T^T,
    \label{eq:PhiVT}
\end{equation}
where $\epsilon^{vr}=+1$. The scalar master field $\Phi_S$ is defined by the reconstruction relations \eqref{eq:PhiS}. In vacuum, the master equations read
\begin{equation}
    2H\partial_v\partial_r\Phi_I+\partial_r(F\partial_r\Phi_I)-\mathcal V_I(r)\Phi_I=0,\qquad I=S,V,T,
    \label{eq:MEKI}
\end{equation}
with potentials
\begin{align}
    \mathcal V_S&=\frac{2k_S^2}{r^2}\left(1-\frac{r\alpha_S}{D-2}\right)+\frac{D-3}{r}\left(\frac{(D-2)F}{r}-\partial_r F-2F\alpha_S\right)\notag\\
    &\quad+F(\partial_r\alpha_S+\alpha_S^2)+(\partial_r F)\alpha_S,
    \label{eq:VS}\\
    \mathcal V_V&=\frac{m_V}{r^2}+\frac{D(D-2)F}{4r^2}-\frac{D-2}{2r}\partial_r F,
    \label{eq:VV}\\
    \mathcal V_T&=\frac{k_T^2+2}{r^2}+\frac{(D-2)(D-4)F}{4r^2}+\frac{D-2}{2r}\partial_r F.
    \label{eq:VT}
\end{align}
For $D=4$ and $\Lambda=0$, $F\mathcal V_S$ and $F\mathcal V_V$ are the Zerilli and Regge--Wheeler potentials, respectively.

We reconstruct the metric perturbation $h_{\mu\nu}^{\rm RW}$ from the master fields in RW gauge.

\paragraph{Scalar}
With $f_a^S=H_T^S=0$, the metric perturbation is
\begin{equation}
    h_{ab}^{\rm RW}=G_{ab}Y,\qquad h_{aA}^{\rm RW}=0,\qquad h_{AB}^{\rm RW}=2r^2P_Sq_{AB}Y,
    \label{eq:RWS}
\end{equation}
where
\begin{align}
    P_S&=\frac{2L-(D-2)r\partial_r F}{4(D-2)r^{(D-2)/2}}\Phi_S+\frac{(H\partial_v+F\partial_r)(r^{(D-2)/2}L\Phi_S)}{2r^{D-3}L},\notag\\
    G_{ab}&=\frac{r^{4-D}}{L}\left(\nabla_a\nabla_b-\frac12g_{ab}g^{cd}\nabla_c\nabla_d\right)(r^{(D-2)/2}L\Phi_S)-(D-4)g_{ab}P_S.
    \label{eq:PhiS}
\end{align}

\paragraph{Vector}
With $H_T^V=0$, the nonvanishing components are
\begin{equation}
    h_{vA}^{\rm RW}=\frac{F\partial_r\Psi_V+H\partial_v\Psi_V}{m_Vr^{D-4}}V_A,\qquad h_{rA}^{\rm RW}=-\frac{H\partial_r\Psi_V}{m_Vr^{D-4}}V_A.
    \label{eq:RWV}
\end{equation}

\paragraph{Tensor}
The nonvanishing components are
\begin{equation}
    h_{AB}^{\rm RW}=r^{(6-D)/2}\Phi_T\mathbb T_{AB}.
    \label{eq:RWT}
\end{equation}

\section{Flat-space soft-graviton theorem in a spherical-mode basis}
\label{app:flatsoft}

We express the flat-space leading soft-graviton theorem~\cite{Weinberg:1965nx} in the spherical-mode basis used in the near-horizon analysis.

We consider linearized gravity in $D$-dimensional Minkowski spacetime in Cartesian coordinates $X^\mu=(t,X^i)$, $i=1,\ldots,D-1$. For the radiative sector, we impose the transverse traceless gauge
\begin{equation}
    h_{0\mu}=0,\qquad \partial^ih_{ij}=0,\qquad \delta^{ij}h_{ij}=0.
\end{equation}
The free field admits the plane-wave expansion
\begin{equation}
    h_{ij}(X)=2\sum_{\lambda=1}^{D(D-3)/2}\int\frac{\dd^{D-1}\mathbf q}{(2\pi)^{D-1}2\omega}\left[\epsilon_{ij}^{(\lambda)}(\hat q)\alpha_\lambda(\mathbf q)e^{-i\omega t+i\mathbf q\cdot\mathbf X}+\mathrm{h.c.}\right].
    \label{eq:hPlane}
\end{equation}
Here $q^\mu=\omega(1,\hat q)$ with $\omega>0$ and $\hat q\in S^{D-2}$. The polarization tensors satisfy
\begin{equation}
    \hat q^i\epsilon_{ij}^{(\lambda)}=0,\qquad \delta^{ij}\epsilon_{ij}^{(\lambda)}=0,\qquad \sum_\lambda\epsilon_{ij}^{(\lambda)}\epsilon_{kl}^{(\lambda)*}=P_{i(k}P_{l)j}-\frac{P_{ij}P_{kl}}{D-2},
\end{equation}
where $P_{ij}=\delta_{ij}-\hat q_i\hat q_j$. The commutation relation is
\begin{equation}
    [\alpha_\lambda(\mathbf q),\alpha_{\tilde\lambda}^\dagger(\tilde{\mathbf q})]=2\omega(2\pi)^{D-1}\delta_{\lambda\tilde\lambda}\delta^{D-1}(\mathbf q-\tilde{\mathbf q}).
    \label{eq:alphaComm}
\end{equation}
The vacuum and one-graviton states are defined by
\begin{equation}
    \alpha_\lambda(\mathbf q)\ket{0}_{\mathrm M}=0,\qquad \ket{\mathbf q,\lambda}=\alpha_\lambda^\dagger(\mathbf q)\ket{0}_{\mathrm M}.
\end{equation}
Writing $\mathbf q=\omega\hat q(x)$, we introduce the polarization tensors on the momentum sphere
\begin{equation}
    e_{AB}^{(\lambda)}(x)=\partial_A\hat q^i\partial_B\hat q^j\epsilon_{ij}^{(\lambda)}(\hat q),\qquad \sum_\lambda e_{AB}^{(\lambda)}e_{CD}^{(\lambda)*}=q_{A(C}q_{D)B}-\frac{q_{AB}q_{CD}}{D-2},
\end{equation}
where $q_{AB}=\partial_A\hat q^i\partial_B\hat q_i$. Using the real orthonormal tensor harmonics $\mathcal Y_{AB}^{I,\ell\sigma}$ in \eqref{eq:Ynorm}, we define
\begin{equation}
    U^I_{\ell\sigma,\lambda}(x)=\mathcal Y^{AB,I,\ell\sigma}(x)e_{AB}^{(\lambda)}(x),\qquad \alpha^I_{\omega\ell\sigma}=\sum_\lambda\int\dd\Omega_{D-2}\,U^I_{\ell\sigma,\lambda}(x)\alpha_\lambda(\omega,x).
\end{equation}
The completeness relations for the polarization tensors and tensor harmonics give
\begin{align}
    \sum_\lambda\int\dd\Omega_{D-2}\,U^I_{\ell\sigma,\lambda}(x)U^{J*}_{\tilde\ell\tilde\sigma,\lambda}(x)&=\delta^{IJ}\delta_{\ell\tilde\ell}\delta_{\sigma\tilde\sigma},\notag\\
    \sum_{I,\ell,\sigma}U^{I*}_{\ell\sigma,\lambda}(x)U^I_{\ell\sigma,\tilde\lambda}(\tilde x)&=\delta_{\lambda\tilde\lambda}\delta_{D-2}(x,\tilde x).
\end{align}
Hence the transformation is unitary at fixed $\omega$, with inverse
\begin{equation}
    \alpha_\lambda(\omega,x)=\sum_{I,\ell,\sigma}U^{I*}_{\ell\sigma,\lambda}(x)\alpha^I_{\omega\ell\sigma}.
\end{equation}
The spherical one-graviton states are defined by
\begin{equation}
    \ket{\omega,\ell,\sigma;I}=\alpha^{I\dagger}_{\omega\ell\sigma}\ket{0}_{\mathrm M},
\end{equation}
and the two bases are related by
\begin{align}
    \ket{\omega,\ell,\sigma;I}&=\sum_\lambda\int\dd\Omega_{D-2}\,U^{I*}_{\ell\sigma,\lambda}(x)\ket{\omega,x,\lambda},\notag\\
    \ket{\omega,x,\lambda}&=\sum_{I,\ell,\sigma}U^I_{\ell\sigma,\lambda}(x)\ket{\omega,\ell,\sigma;I}.
\end{align}
Using \eqref{eq:alphaComm}, we obtain
\begin{equation}
    [\alpha^I_{\omega\ell\sigma},\alpha^{J\dagger}_{\tilde\omega\tilde\ell\tilde\sigma}]=2(2\pi)^{D-1}\omega^{3-D}\delta^{IJ}\delta(\omega-\tilde\omega)\delta_{\ell\tilde\ell}\delta_{\sigma\tilde\sigma}.
\end{equation}

Substituting the inverse transformation into \eqref{eq:hPlane} and using $\dd^{D-1}\mathbf q=\omega^{D-2}\dd\omega\,\dd\Omega_{D-2}$, we obtain
\begin{align}
    h_{ij}(X)={}&\frac{1}{(2\pi)^{D-1}}\int_0^\infty\dd\omega\,\omega^{D-3}e^{-i\omega t}\sum_{I,\ell,\sigma}\alpha^I_{\omega\ell\sigma}\notag\\
    &\times\int\dd\Omega_{D-2}(\tilde x)\,\partial^A\hat q_i\partial^B\hat q_j\,\mathcal Y_{AB}^{I,\ell\sigma}(\tilde x)e^{i\omega\hat q\cdot\mathbf X}+\mathrm{h.c.},
\end{align}
where $\hat q=\hat q(\tilde x)$. At future null infinity, we use retarded coordinates
\begin{equation}
    t=u+r,\qquad \mathbf X=r\hat x(x).
\end{equation}
Since $h_{AB}=r^2\partial_A\hat x^i\partial_B\hat x^j h_{ij}$, we have
\begin{align}
    h_{AB}(u,r,x)={}&\frac{r^2}{(2\pi)^{D-1}}\int_0^\infty\dd\omega\,\omega^{D-3}e^{-i\omega u}\sum_{I,\ell,\sigma}\alpha^I_{\omega\ell\sigma}\notag\\
    &\times\int\dd\Omega_{D-2}(\tilde x)\,\partial_A\hat x^i\partial_B\hat x^j\partial^C\hat q_i\partial^E\hat q_j\,\mathcal Y_{CE}^{I,\ell\sigma}(\tilde x)e^{i\omega r(\hat q\cdot\hat x-1)}+\mathrm{h.c.}
\end{align}
For fixed $\omega>0$ and $r\to\infty$, the outgoing stationary point is $\hat q=\hat x$, giving the factor $(2\pi/\omega r)^{(D-2)/2}e^{-i\pi(D-2)/4}$. The other stationary point, $\hat q=-\hat x$, gives a rapidly oscillating contribution that vanishes for wave packets supported away from zero frequency. The leading angular perturbation is therefore
\begin{equation}
    h_{AB}(u,r,x)\simeq r^{(6-D)/2}\int_0^\infty\dd\omega\sum_{I,\ell\geq2,\sigma}\mathcal B^{I,\mathrm{out}}_{\omega\ell\sigma}\mathcal Y_{AB}^{I,\ell\sigma}(x)e^{-i\omega u}+\mathrm{h.c.},
\end{equation}
where
\begin{equation}
    \mathcal B^{I,\mathrm{out}}_{\omega\ell\sigma}=\frac{e^{-i\pi(D-2)/4}}{(2\pi)^{D/2}}\omega^{(D-4)/2}\alpha^{I,\mathrm{out}}_{\omega\ell\sigma}.
    \label{eq:Bout}
\end{equation}
Similarly, at past null infinity, using advanced coordinates and antipodally matching the angular coordinates, we obtain
\begin{equation}
    \mathcal B^{I,\mathrm{in}}_{\omega\ell\sigma}=\frac{e^{i\pi(D-2)/4}}{(2\pi)^{D/2}}\omega^{(D-4)/2}\alpha^{I,\mathrm{in}}_{\omega\ell\sigma}.
    \label{eq:Bin}
\end{equation}
The commutation relation for the radiative coefficients on either branch is
\begin{equation}
    [\mathcal B^I_{\omega\ell\sigma},\mathcal B^{J\dagger}_{\tilde\omega\tilde\ell\tilde\sigma}]=\frac{1}{\pi\omega}\delta^{IJ}\delta(\omega-\tilde\omega)\delta_{\ell\tilde\ell}\delta_{\sigma\tilde\sigma},
    \label{eq:BComm}
\end{equation}
with the same normalization as the near-horizon modes.

For massless hard particles, we write $p_i^\mu=E_i(1,\hat x_i)$ and $q^\mu=\omega(1,\hat x)$. In a real polarization basis, with the incoming soft mode antipodally matched, the crossed form of the leading soft-graviton theorem \cite{Weinberg:1965nx,He:2014laa} reads
\begin{align}
    &\lim_{\omega\to0^+}\omega\bra{\mathrm{out}}\left(\alpha_\lambda^{\mathrm{out}}(\mathbf q)\mathcal S_{\mathrm M}-\mathcal S_{\mathrm M}\alpha_\lambda^{\mathrm{in}\dagger}(\mathbf q)\right)\ket{\mathrm{in}}\notag\\
    &\quad=2\left[\sum_{j\in\mathrm{out}}\frac{\omega p_j^ip_j^k\epsilon_{ik}^{(\lambda)*}}{p_j\cdot q}-\sum_{k\in\mathrm{in}}\frac{\omega p_k^ip_k^j\epsilon_{ij}^{(\lambda)*}}{p_k\cdot q}\right]\mathcal M_{\mathrm M},
    \label{eq:Weinberg}
\end{align}
where $\mathcal M_{\mathrm M}=\bra{\mathrm{out}}\mathcal S_{\mathrm M}\ket{\mathrm{in}}$.

For a hard particle with momentum $p^\mu=E(1,\hat y)$, we set $z=\hat x\cdot\hat y$. Using $p\cdot q=-E\omega(1-z)$ and the polarization completeness relation, we obtain
\begin{align}
    \sum_\lambda e_{AB}^{(\lambda)}\frac{\omega p^ip^j\epsilon_{ij}^{(\lambda)*}}{p\cdot q}&=-E\left(\frac{D_AzD_Bz}{1-z}-\frac{q_{AB}}{D-2}\frac{D_CzD^Cz}{1-z}\right)\notag\\
    &=-E\left(D_AD_B-\frac{q_{AB}}{D-2}D^2\right)\left[(1-z)\log(1-z)\right],
\end{align}
where we have used $D_AD_Bz=-q_{AB}z$. The soft factor is thus of scalar type, and its projections onto the vector and tensor sectors vanish. Projecting onto the scalar-type tensor harmonics and integrating by parts twice gives
\begin{equation}
    -E\sqrt{b_\ell}\int\dd\Omega_{D-2}(x)\,Y_{\ell m}(x)(1-z)\log(1-z).
    \label{eq:softProj}
\end{equation}

Using the Funk--Hecke formula,
\begin{align}
    \int\dd\Omega_{D-2}(x)\,Y_{\ell m}(x)(1-z)^s={}&\operatorname{vol}(S^{D-2})\frac{2^s\Gamma(D-2)\Gamma(s+(D-2)/2)}{\Gamma((D-2)/2)\Gamma(s+D-2)}\notag\\
    &\times\frac{(-s)_\ell}{(s+D-2)_\ell}Y_{\ell m}(y),
\end{align}
where $(a)_\ell$ is the rising factorial, and differentiating with respect to $s$ at $s=1$, we obtain for $\ell\geq2$
\begin{equation}
    \int\dd\Omega_{D-2}(x)\,Y_{\ell m}(x)(1-z)\log(1-z)=\operatorname{vol}(S^{D-2})\Gamma(D-1)\frac{\Gamma(\ell-1)}{\Gamma(\ell+D-1)}Y_{\ell m}(y).
\end{equation}
Using \eqref{eq:Bout}, \eqref{eq:Bin} and \eqref{eq:softProj}, the soft-graviton theorem in the spherical-mode basis becomes
\begin{align}
    &\lim_{\omega\to0^+}\omega^{(6-D)/2}\bra{\mathrm{out}}\left(\mathcal B^{S,\mathrm{out}}_{\omega\ell m}\mathcal S_{\mathrm M}-\mathcal S_{\mathrm M}\mathcal B^{S,\mathrm{in}\dagger}_{\omega\ell m}\right)\ket{\mathrm{in}}\notag\\
    &\quad=-\frac{2^{D/2}e^{-i\pi(D-2)/4}\Gamma(D/2)}{\pi}\frac{\sqrt{b_\ell}\Gamma(\ell-1)}{\Gamma(\ell+D-1)}\notag\\
    &\qquad\times\left[\sum_{j\in\mathrm{out}}E_jY_{\ell m}(x_j)-\sum_{k\in\mathrm{in}}E_kY_{\ell m}(x_k)\right]\mathcal M_{\mathrm M},\qquad \ell\geq2.
    \label{eq:softM}
\end{align}
The factor $\omega^{(6-D)/2}$ arises when the soft theorem is expressed in the spherical-mode basis at null infinity. The momentum-space soft theorem retains its usual $1/\omega$ pole.

\bibliographystyle{JHEP}
\bibliography{reference}
\end{document}